\documentclass[11pt,a4paper]{article}

\usepackage[T1]{fontenc}
\usepackage[utf8]{inputenc}
\usepackage{lmodern}
\usepackage[margin=1in]{geometry}
\usepackage{amsmath,amssymb,amsthm}
\usepackage{booktabs}
\usepackage{array}
\IfFileExists{microtype.sty}{\usepackage{microtype}}{}
\usepackage[round,authoryear]{natbib}
\usepackage[hidelinks]{hyperref}

\DeclareMathOperator{\Corr}{Corr}
\DeclareMathOperator{\Cov}{Cov}
\DeclareMathOperator{\Var}{Var}
\DeclareMathOperator{\Med}{Med}
\DeclareMathOperator{\CV}{CV}
\DeclareMathOperator{\IF}{IF}
\DeclareMathOperator{\sgn}{sign}

\newcommand{\E}{\mathbb{E}}
\newcommand{\Prob}{\mathbb{P}}
\newcommand{\ind}[1]{\mathbf{1}\{#1\}}
\newcommand{\rhop}{\rho_{\mathrm P}}
\newcommand{\rhophat}{\widehat{\rho}_{\mathrm P}}
\newcommand{\op}{o_P}
\newcommand{\Op}{O_P}

\newtheorem{theorem}{Theorem}
\newtheorem{proposition}{Proposition}
\newtheorem{corollary}{Corollary}
\newtheorem{lemma}{Lemma}
\theoremstyle{remark}

\title{Inference for robust-reference distance-profile correlation:
regular theory and finite-sample behavior}
\author{\begin{minipage}{.95\textwidth}\centering
Jialiang Yao\textsuperscript{1} and Johan F. Hoorn\textsuperscript{2,3,4,5}\\[0.7em]
\small
\textsuperscript{1}Department of Statistics and Operations Research,\\
University of North Carolina at Chapel Hill, Chapel Hill, NC, USA\\[0.25em]
\textsuperscript{2}School of Design, The Hong Kong Polytechnic University,\\
Hung Hom, Hong Kong SAR\\[0.25em]
\textsuperscript{3}Department of Computing, The Hong Kong Polytechnic University,\\
Hung Hom, Hong Kong SAR\\[0.25em]
\textsuperscript{4}Research Institute for Quantum Technology (RIQT),\\
The Hong Kong Polytechnic University, Hung Hom, Hong Kong SAR\\[0.25em]
\textsuperscript{5}Department of Communication Science,\\
Vrije Universiteit Amsterdam, Netherlands
\end{minipage}}
\date{30 November 2026}
\begin{document}
\maketitle
\begin{abstract}
Distance-profile correlation measures whether the same units depart strongly from their marginal reference levels, regardless of the direction of departure. We study an estimator that fits, in each margin, a Huber location at a scale set by the median and the median absolute deviation (MAD), and then correlates the absolute deviations from these references. For independent and identically distributed pairs from a fixed law that satisfies regularity conditions, we derive the complete influence function and a consistent plug-in variance estimator. The influence function carries uncertainty through the median, the MAD, the Huber location and the joint moments of the two distances, and it keeps the dependence within each pair. At zero correlation, weaker moment conditions suffice. Outside this theory, a shared-sign example with zero density at the median shows that fitting can create association: the two fitted references err in the same direction and the fitted scale collapses, so distances that are independent in the population show large sample correlation. Within the theory, intervals can still undercover. For skewed lognormal laws, Wald intervals undercover even with the population references, and diagnostics point to dependence between the estimate and its standard error rather than to reference estimation. A Fisher transformation helps little. In a Gaussian benchmark, where reference estimation has no first-order effect, coverage estimates are .936--.946 for nominal .95 intervals. Fitted references are therefore part of the estimator and must be carried into inference, and strongly skewed distances need better-calibrated intervals.
\end{abstract}

\section{Introduction}
\label{sec:introduction}
For two measurements on the same observational units, interest may lie in whether larger departures from a reference level in one variable tend to accompany larger departures in the other, regardless of direction. For example, two sensors on the same manufactured item may both record large departures from their respective central levels, with either positive or negative signs. Pearson correlation summarizes signed linear association: positive and negative products of mean-centered measurements can cancel across units even when the magnitudes of departures are associated. Correlating absolute departures addresses this question about magnitudes. The sensor example motivates the target; the evidence in this paper is theoretical and simulation based.

Let $(X,Y)$ denote the two measurements on one unit, with their joint distribution specifying the paired population. Let $T_X$ and $T_Y$ be population reference levels representing the centers of the two margins. We choose a Huber location for each reference: its estimating equation clips large residual contributions, with scale determined by the marginal median and median absolute deviation (MAD). Section~2 gives the precise construction. We study the profile correlation
\[
\rhop=\Corr\bigl(|X-T_X|,|Y-T_Y|\bigr),
\]
where the subscript $\mathrm P$ stands for \emph{profile}. The two absolute deviations measure distance from each margin's reference on its original measurement scale. Their Pearson correlation summarizes linear association between departure magnitudes across units.

One motivation is the correlation-of-divergency construction of \citet{hoorn2026}, which correlates all-to-all distance profiles. Replacing an observation's average distance to the rest of its group by its distance from one robust reference gives a different, readily interpretable profile. For squared all-to-all distances, the profile contains both a distance from the sample mean and a common variance floor (Supplement S3.2). The choice between these profiles depends on whether the scientific question concerns divergence within a group or departure from its reference level.

The target family has close antecedents. Magnitude correlation is $\Corr(|X|,|Y|)$ \citep{afuecheta2023}; fixing our references gives that construction after translation. Centered Fr\'echet correlation uses distances from fitted Fr\'echet means \citep[Section~3]{fout2023}. Estimated-center effects also arise for mean absolute deviation \citep{segers2014}, and joint asymptotics of medians and MADs have a substantial history \citep{falk1997,mazumder2009}. Table~\ref{tab:targets} locates the present target among these constructions.

This paper makes three contributions. First, we derive the complete paired first-order expansion of $\rhophat$ through the median--MAD--Huber chain. It shows how estimation error in the two fitted references enters the profile moments, and it retains their covariances with the direct profile moments. Second, we show that the plug-in variance of this expansion is consistent, which yields a studentized Wald interval. Third, at zero profile correlation, the studentized statistic remains asymptotically normal under weaker moment conditions that allow infinite fourth moments. General multistep estimation and nonsmooth estimation theory provide the framework \citep{newey1994,chen2003,vdv1998}. The technical work here verifies the quantile, moving-boundary and empirical-process steps for this particular estimator.

These results are pointwise and first order. They do not describe behavior when a regularity condition fails, or the accuracy of the intervals at practical sample sizes. The finite-sample analysis addresses these two questions. In a nonregular shared-sign model, the population profiles are independent and $\rhop=0$. Correlated location errors nevertheless produce positive fitted profile correlation when the scale is fixed, and full median/MAD fitting amplifies it. Regular-law studies compare Gaussian and skew margins, and isolate reference uncertainty by fixing references at population values. In the lognormal designs, Wald intervals undercover even with both references known. Reference fitting can therefore distort the fitted profiles themselves, whereas undercoverage persists without reference fitting. The two problems require separate attention.

\begin{table}[htbp]
\centering\small
\caption{Targets for paired scalar observations. Reflection changes the
sign of one margin. Usual moment and nondegeneracy conditions apply.}
\label{tab:targets}
\begin{tabular}{@{}>{\raggedright\arraybackslash}p{.26\linewidth}p{.46\linewidth}p{.20\linewidth}@{}}
\toprule
Measure & Question / target & Reflection\\
\midrule
Pearson & Signed standardized covariance & Sign reverses\\
Magnitude correlation & Correlation of absolute values at a specified origin & Invariant\\
Centered Fr\'echet correlation & Correlation of distances from Fr\'echet means & Invariant\\
Hoorn--Ho $c_\delta$ & Correlation of all-to-all divergence profiles & Invariant\\
Profile $\rhop$ & Correlation of distances from median/MAD-scaled Huber references & Invariant\\
\bottomrule
\end{tabular}
\end{table}
\section{Target and estimator}
\label{sec:estimand}
Let $Z_i=(X_i,Y_i)$, $i=1,\ldots,n$, be IID copies of $(X,Y)$, so that each pair holds the two measurements on one unit. For each margin $W\in\{X,Y\}$, define the median $m_W$, raw MAD $d_W$, scale $s_W$, and Huber reference $T_W$ by
\begin{equation}
\begin{gathered}
m_W=\Med(W),\qquad d_W=\Med|W-m_W|,\qquad s_W=kd_W,\\
\E\psi_c\{(W-T_W)/s_W\}=0,\qquad
\psi_c(u)=\max\{-c,\min(u,c)\}.
\end{gathered}
\label{eq:huber}
\end{equation}
We fix $k=1.4826$, which makes $s_W$ equal to the standard deviation at a normal margin, and $c=1.345$, the usual choice for 95\% efficiency at the normal model \citep{huber1964,rousseeuw1993,huber2009}. Because $\psi_c\{u/(kd_W)\}=\psi_{ckd_W}(u)/(kd_W)$, the equation for $T_W$ clips residuals at $\pm ck\,d_W$, so $T_W$ depends on the two constants only through their product $ck$. At a symmetric margin, $T_W$ is the center of symmetry for every choice. Under asymmetry, a different value of $ck$ generally gives a different $T_W$ and hence a different target.

The estimator replaces each population quantity by its sample analogue. Let $\widehat m_W$ be the sample median and $\widehat d_W$ the sample median of $|W_i-\widehat m_W|$, both with the midpoint convention of Supplement S1.1, and let $\widehat T_W$ solve
\[
\frac1n\sum_{i=1}^n\psi_c\left(\frac{W_i-\widehat T_W}{k\widehat d_W}\right)=0.
\]
Theorem~\ref{thm:regular} also covers an approximate root, under the score-residual bound in Supplement S1.7.

Put $a=|X-T_X|$ and $b=|Y-T_Y|$. We call them the distance profiles, or radii. Write
\[
M=(\nu,\mu_a,\mu_b,q_a,q_b)^\top
   =(\E(ab),\E a,\E b,\E a^2,\E b^2)^\top,\qquad
v_a=q_a-\mu_a^2,\quad v_b=q_b-\mu_b^2.
\]
For $v_a,v_b>0$, the target and its estimator are
\begin{equation}
\rhop=\frac{\nu-\mu_a\mu_b}{\sqrt{v_av_b}},\qquad
\rhophat=
\frac{\sum_i(\widehat a_i-\bar a)(\widehat b_i-\bar b)}
{\{\sum_i(\widehat a_i-\bar a)^2\sum_i(\widehat b_i-\bar b)^2\}^{1/2}},
\label{eq:rho}
\end{equation}
where $\widehat a_i=|X_i-\widehat T_X|$, $\widehat b_i=|Y_i-\widehat T_Y|$, $\bar a=n^{-1}\sum_i\widehat a_i$ and $\bar b=n^{-1}\sum_i\widehat b_i$. The estimator is undefined when either fitted profile has zero empirical variance. Positive $\rhop$ means that larger distances in one margin tend to accompany larger distances in the other, and negative $\rhop$ means the reverse. Zero $\rhop$ means only that the two radii are uncorrelated. We call $\mathcal H_0:\rhop=0$ the \emph{weak null}, because it permits dependence between $X$ and $Y$.

\section{Pointwise inference}
\label{sec:inference}
The derivation uses quantile linearization, Z-estimation and the delta method \citep{vdv1998,mazumder2009}. The specific task is to propagate the entire reference chain into paired profile moments and justify the plug-in studentizer. Full conditions and proofs are in Supplement S1.
\subsection{Reference and joint-moment influences}
The reference for each margin is built in three steps: the median $m$, the MAD $d$ about $m$, and the Huber location $T$ at scale $s=kd$. An error in an earlier step propagates to the later ones. For one margin, suppress the subscript $W$ and put
\[
\zeta=\frac{W-T}{s},\qquad
A=\Prob(|\zeta|<c),\qquad
B=\E\{\zeta\ind{|\zeta|<c}\}.
\]
Here $A$ is the probability that a residual lies in the linear part of the Huber score. At the Huber root, $B=c\{\Prob(\zeta\le-c)-\Prob(\zeta\ge c)\}$, so $B$ is nonzero when the two tails are clipped with different probabilities. At a regular continuous marginal law, the nuisance influences are, almost surely,
\begin{align}
\IF_m(w)
&=
\frac{1/2-\ind{w\le m}}{f(m)},
\label{eq:IFmedian}\\
\IF_d(w)
&=
\frac{
1/2-\ind{|w-m|\le d}
-\{f(m+d)-f(m-d)\}\IF_m(w)
}{
f(m+d)+f(m-d)
},
\label{eq:IFmad}\\
\IF_T(w)
&=
\frac{s}{A}
\psi_c\left(\frac{w-T}{s}\right)
-\frac{B}{A}k\IF_d(w).
\label{eq:IFhuber}
\end{align}
The median influence is the familiar $\pm1/\{2f(m)\}$. The MAD influence records whether $w$ lies within distance $d$ of the median, and its second term corrects for the estimated median unless $f(m+d)=f(m-d)$ \citep{mazumder2009}. The Huber influence has a direct clipped-score term and a term from the estimated scale. Because $d$ is the raw MAD, the scale term carries the factor $k$. Supplement S1.2 derives it in both the raw and scaled coordinates. The scale term vanishes when $B=0$, for example at a symmetric law, but not in general.

The reference errors enter the profile moments because a shift of $T_X$ by $h$ changes each distance $|X-T_X|$ by approximately $-h\,\sgn(X-T_X)$. Write $\dot M_X=\partial M/\partial T_X$ and $\dot M_Y=\partial M/\partial T_Y$ for the derivatives of the population moment vector with respect to the two references. With
\[
\begin{aligned}
g_X&=\E\sgn(X-T_X),& e_X&=\E\{\sgn(X-T_X)b\},\\
g_Y&=\E\sgn(Y-T_Y),& e_Y&=\E\{\sgn(Y-T_Y)a\},
\end{aligned}
\]
they are
\[
\dot M_X=\begin{pmatrix}-e_X\\-g_X\\0\\-2\E(X-T_X)\\0\end{pmatrix},\qquad
\dot M_Y=\begin{pmatrix}-e_Y\\0\\-g_Y\\0\\-2\E(Y-T_Y)\end{pmatrix}.
\]
Here $g_X$ is the imbalance between observations above and below $T_X$, and $e_X$ weights that imbalance by the other distance $b$. The complete moment influence is the direct term plus each reference influence multiplied by its derivative:
\begin{equation}
\IF_M(Z)=
\begin{pmatrix}ab-\nu\\a-\mu_a\\b-\mu_b\\a^2-q_a\\b^2-q_b\end{pmatrix}
+\dot M_X\IF_{T_X}(X)+\dot M_Y\IF_{T_Y}(Y).
\label{eq:momentIF}
\end{equation}
The correlation is a smooth function of $M$. With $D=\sqrt{v_av_b}$, the delta method gives
\begin{equation}
\begin{split}
\IF_\rho&=\nabla\rhop^\top\IF_M,\\
\nabla\rhop&=
\left(\frac1D,-\frac{\mu_b}D+\frac{\rhop\mu_a}{v_a},
-\frac{\mu_a}D+\frac{\rhop\mu_b}{v_b},
-\frac{\rhop}{2v_a},-\frac{\rhop}{2v_b}\right)^\top.
\end{split}
\label{eq:fullIF}
\end{equation}
We write $\IF_\rho$ and $V_\rho$ for the influence function and asymptotic variance of $\rhophat$.

Each pair $Z_i$ contributes one scalar value $\IF_\rho(Z_i)$, which combines its direct profile terms with the reference terms of both margins. The variance $V_\rho=\E\IF_\rho(Z)^2$ therefore retains the covariances between the numerator and denominator moments, between direct and reference terms, and between the two references. Each margin has three nuisance estimating equations, for its median, MAD and Huber location. Their derivative is block diagonal across margins, but the covariance of their scores is not, because $X_i$ and $Y_i$ come from the same unit.

To estimate $V_\rho$, evaluate $\IF_\rho$ at each pair with every population quantity replaced by its sample counterpart: $\widehat m_W,\widehat d_W,\widehat T_W$ for the references, Gaussian kernel estimates for the densities $f(m)$ and $f(m\pm d)$ (Corollary~\ref{cor:implementedregular}), and sample averages at the fitted references for $A$, $B$, $g$, $e$, $\E(X-T_X)$ and the profile moments. This gives $\widehat{\IF}_{\rho,i}$ and
\begin{equation}
\widehat V_\rho=\frac1{n-1}\sum_i
 (\widehat{\IF}_{\rho,i}-\overline{\widehat{\IF}}_\rho)^2.
\label{eq:variance}
\end{equation}
The fitted influences need not average exactly to zero, so \eqref{eq:variance} centers them. Theorem~\ref{thm:regular} shows that $\widehat V_\rho$ is consistent. The proof in Supplement S1.5 controls the fitted references and kernel densities uniformly near the population values.

\subsection{Regular law and reduced-moment null results}
The conditions, stated in full in Supplement S1.0, fall into two groups. Conditions R1--R4 concern the law.
\begin{description}
\item[R1] The pairs $Z_i$ are IID.
\item[R2] Each margin has a unique median and a positive raw MAD, with a
continuous positive density near $m$, $m-d$ and $m+d$.
\item[R3] Each Huber root is unique, $A>0$, and there is no mass at the
reference or clipping points. The profile variances and $V_\rho$ are positive.
\item[R4] For some $\eta>0$,
$\E\{a^{4+\eta}+b^{4+\eta}+(ab)^{2+\eta}\}<\infty$.
\end{description}
Conditions R5--R6 concern the procedure. R5 requires measurable, consistent fits whose Huber score residual is $\op(n^{-1/2})$, and boundary-density estimates that are uniformly consistent near the required boundaries. R6 requires local empirical-process control of the functions that enter the expansion.

\begin{theorem}[Pointwise inference at a regular law]
\label{thm:regular}
Under R1--R6,
\[
\sqrt{n}\,(\rhophat-\rhop)=n^{-1/2}\sum_{i=1}^n\IF_\rho(Z_i)+\op(1)
\ \Rightarrow\ N(0,V_\rho),\qquad
\widehat V_\rho\to_P V_\rho>0.
\]
Consequently,
\[
\frac{\sqrt{n}\,(\rhophat-\rhop)}{\widehat V_\rho^{1/2}}\Rightarrow N(0,1).
\]
\end{theorem}

R5 and R6 are high-level conditions on the procedure. For the procedure specified next, they follow from R1--R4. The proof in S1.8 verifies R5, using the kernel density results of S1.5, and Lemma~\ref{lem:profileclasses} in S1.3 then supplies R6.

\begin{corollary}[The specified reference construction]
\label{cor:implementedregular}
Assume R1--R4. Use midpoint median and MAD estimates, a measurable empirical Huber root with absolute score residual at most $\epsilon_0/n$ for a fixed $0<\epsilon_0<\infty$ (or an exact root), and Gaussian boundary-density estimates with bandwidth $1.06\,\widehat\sigma_W n^{-1/5}$, where $\widehat\sigma_W$ is the sample standard deviation. Then R5 and R6 hold, and the conclusions of Theorem~\ref{thm:regular} hold pointwise.
\end{corollary}

At positive profile variances, the resulting Wald interval is
\[
\rhophat\pm z_{1-\alpha/2}\,(\widehat V_\rho/n)^{1/2}.
\]

At the weak null, the expansion simplifies. In the gradient \eqref{eq:fullIF}, every term that comes from the denominator $D$ carries the factor $\rhop$: the coefficients $-\rhop/(2v_a)$ and $-\rhop/(2v_b)$ of the squared moments $q_a=\E a^2$ and $q_b=\E b^2$, and the parts $\rhop\mu_a/v_a$ and $\rhop\mu_b/v_b$ of the mean coefficients. At $\rhop=0$ they all vanish, and $\nabla\rhop=(1/D,-\mu_b/D,-\mu_a/D,0,0)^\top$. Intuitively, $\rhophat$ is an estimated profile covariance divided by an estimated $D$. At the null the estimated covariance is $\Op(n^{-1/2})$, so the error in the estimated $D$ enters only through a product of two small terms. The squared moments, whose central limit theorem needs fourth moments, then need only a law of large numbers. Substituting \eqref{eq:momentIF} gives the null influence function $H_0$, which is $\IF_\rho$ evaluated at $\rhop=0$:
\[
H_0(Z)=\frac{(a-\mu_a)(b-\mu_b)
 -(e_X-\mu_b g_X)\IF_{T_X}(X)
 -(e_Y-\mu_a g_Y)\IF_{T_Y}(Y)}{D}.
\]
The first term is the influence of the profile covariance with the references held fixed. The other two terms carry the reference uncertainty. Moving $T_X$ by a small $\delta$ changes each $a$ by $-\delta\sgn(X-T_X)$, and so changes the profile covariance by $-\delta\Cov\{\sgn(X-T_X),b\}=-\delta(e_X-\mu_bg_X)$. The same holds for $T_Y$ with $e_Y-\mu_ag_Y=\Cov\{\sgn(Y-T_Y),a\}$. These weights vanish at independence and at some symmetric dependent nulls, but not in general.

\begin{corollary}[Reduced-moment weak-null inference]
\label{cor:weaknull}
At a fixed law with $\rhop=0$, assume R1--R3, with the condition $V_\rho>0$ in R3 replaced by $0<V_0=\E H_0(Z)^2<\infty$, and replace R4 by
\[
\E\{a^{2+\eta}+b^{2+\eta}+(ab)^{2+\eta}\}<\infty
\quad\text{for some }\eta>0.
\]
Use the procedure of Corollary~\ref{cor:implementedregular}. Then
\[
\sqrt{n}\,\rhophat=n^{-1/2}\sum_{i=1}^n H_0(Z_i)+\op(1),\qquad
\widehat V_\rho\to_P V_0,
\]
and $\sqrt{n}\,\rhophat/\widehat V_\rho^{1/2}\Rightarrow N(0,1)$, where $\widehat V_\rho$ is the variance estimator \eqref{eq:variance}.
\end{corollary}

The variance estimator in Corollary~\ref{cor:weaknull} is unrestricted: it is the same estimator \eqref{eq:variance} used away from the null and does not impose $\rhop=0$. S1.6 proves its consistency under the weaker moment conditions, which allow infinite marginal fourth moments.

\section{A nonregular shared-sign example}
\label{sec:failure}
A natural intuition is that independent population radii and a regular population Huber equation should ensure small fitted-profile association at practical sample sizes. The following model shows how that intuition can fail when the median step of the reference chain is nonregular. Let
\begin{equation}
X=S\exp(\tau G_1),\qquad Y=S\exp(\tau G_2),\qquad \tau>0,
\label{eq:sharedsign}
\end{equation}
where $S$ is a symmetric random sign, $G_1,G_2$ are independent standard normals, and $S$ is independent of $(G_1,G_2)$. Each pair has its own sign $S_i$, shared by its two coordinates and independent across pairs. Write $R_X=\exp(\tau G_1)$ and $R_Y=\exp(\tau G_2)$, so that $X=SR_X$, $Y=SR_Y$, and the population radii are $|X|=R_X$ and $|Y|=R_Y$.
\begin{proposition}[Population null and median nonregularity]
\label{prop:sharedsign}
Each margin in \eqref{eq:sharedsign} has unique median and Huber reference zero, raw MAD one, and scaled MAD $k$. The population profiles are independent and $\rhop=0$, although $X,Y$ are dependent. The marginal density satisfies $f(0)=0$, and the midpoint sample median satisfies $\sqrt{n}\,|\widehat m|\to\infty$ in probability. Nevertheless, the population Huber score has the nonzero slope
\[
-\frac Ak=-\frac1k\,\Phi\{\log(ck)/\tau\}<0
\]
at its root.
\end{proposition}
The proof is in S1.9. The proposition separates the two steps of the reference chain. The median step fails. Because $R_X$ has almost no mass near zero, $f(0)=0$ and the median influence $\pm1/\{2f(m)\}$ in \eqref{eq:IFmedian} is infinite. Hence R2 fails, and Theorem~\ref{thm:regular} does not apply. Concretely, when the signs are unbalanced, the sample median lies in the majority sign cluster, at least as far from zero as the smallest observed radius. Under the lognormal radius law this minimum shrinks far more slowly than $n^{-1/2}$, which gives $\sqrt{n}\,|\widehat m|\to\infty$. The sample median is consistent, but slower than root $n$.

The Huber step, by contrast, is regular. At the population scale $s=k$, the Huber score has slope $-A/k$, where $A=\Prob(R_X<ck)$ is the probability of the linear region of the score. For $\tau=.10$, $1-A<10^{-11}$ and the slope is approximately $-1/k=-.67449$. The model therefore lies outside Theorem~\ref{thm:regular} because of the median alone, not because of a nearly flat Huber equation.

Independent population radii do not imply independent fitted references, because both marginal fits use the same observed sign vector. The simplest case fixes the scale at its population value $k$. The Huber equation is then linear in $T$ as long as every residual lies in the linear region $|X_i-T|<ck$, and its root is the sample mean. Since the population references are zero, $\bar X$ and $\bar Y$ are the reference errors themselves. Their second moments are
\begin{equation}
\E(\bar X\bar Y)=\frac{e^{\tau^2}}n,\qquad
\E(\bar X^2)=\E(\bar Y^2)=\frac{e^{2\tau^2}}n,\qquad
\Corr(\bar X,\bar Y)=e^{-\tau^2}.
\label{eq:meanerrors}
\end{equation}
The correlation $e^{-\tau^2}$ is $.990$ at $\tau=.10$. The two errors are nearly equal because $\bar X=n^{-1}\sum_iS_iR_{X,i}$ and $\bar Y=n^{-1}\sum_iS_iR_{Y,i}$ share the signs, and both radii are close to one when $\tau$ is small.

To see how the reference errors enter the fitted profiles, consider the no-crossing event
\[
\mathcal N=\Bigl\{|\widehat T_X|\le\min_iR_{X,i}\ \text{and}\
|\widehat T_Y|\le\min_iR_{Y,i}\Bigr\}.
\]
On $\mathcal N$, each fitted reference lies in the gap between the negative and positive observations of its margin, so moving the reference from zero to $\widehat T_X$ crosses no observation. Each residual $X_i-\widehat T_X$ is then zero or has the sign $S_i$, which gives $\widehat a_i=R_{X,i}-S_i\widehat T_X$, and similarly $\widehat b_i=R_{Y,i}-S_i\widehat T_Y$. The event includes $\widehat T_X=\widehat T_Y=0$, where $\widehat a_i=R_{X,i}$ and $\widehat b_i=R_{Y,i}$, and it includes ties $R_{X,i}=|\widehat T_X|$. Bilinearity then gives the exact identity
\begin{align}
\Cov_n(\widehat a,\widehat b)
={}&\Cov_n(R_X,R_Y)-\widehat T_X\Cov_n(S,R_Y)\notag\\
&-\widehat T_Y\Cov_n(R_X,S)
+\widehat T_X\widehat T_Y\Var_n(S),
\label{eq:samplecov}
\end{align}
where empirical covariances use divisor $n$. The identity involves no approximation on $\mathcal N$. Outside $\mathcal N$ some residual may change sign, and the identity need not hold.

The radii are independent, so the first term of \eqref{eq:samplecov} is centered at zero. The middle terms multiply a reference error by an empirical covariance between the signs and a radius. The last term is the product of the two reference errors, which \eqref{eq:meanerrors} shows to be nearly equal. Its size should be compared with the profile variances. The same argument gives $\Var_n(\widehat a)=\Var_n(R_X)-2\widehat T_X\Cov_n(R_X,S) +\widehat T_X^2\Var_n(S)$, and $\Var_n(R_X)$ is of order $\tau^2$ when $\tau$ is small. In the fixed-scale fit, $\mathcal N$ typically holds, because $|\bar X|$ and $|\bar Y|$ are of order $n^{-1/2}$ while the radii are close to one. Both $\widehat T_X$ and $\widehat T_Y$ are then close to $\bar S$, so the last term of \eqref{eq:samplecov} is close to $\bar S^2$, which is of order $n^{-1}$. Heuristically, the fitted profile correlation is then roughly $\bar S^2/(\tau^2+\bar S^2)$, which is small only when $n\tau^2$ is large, even though $\rhop=0$. This is consistent with the fixed-scale rows of Table~\ref{tab:staged}, where the mean $\rhophat$ falls from $.380$ at $n=80$ to $.112$ at $n=640$.

The full chain adds a second pathway. An imbalance in signs places the sample median in the majority cluster, the MAD about this median is smaller, and the Huber fit at the reduced scale clips observations in the minority cluster. Both fitted references are pulled toward the majority cluster, and they move together because the margins share the sign vector. In \eqref{eq:samplecov}, the reference errors grow while remaining nearly equal across margins. Comparing the fixed-scale and full fits in Section~\ref{sec:scalecollapse} measures this additional amplification.

First-order theory does not predict this amplification. Each margin is symmetric, so $B=c\{\Prob(\zeta\le-c)-\Prob(\zeta\ge c)\}=0$ and the scale term of the Huber influence \eqref{eq:IFhuber} vanishes. A small error in the median or the MAD therefore does not move the Huber reference at first order. In this model the errors are not small. Section~\ref{sec:scalecollapse} reports a mean absolute sample median of about $.8$ and a mean fitted scale well below $k$. The amplification is thus a finite-sample consequence of the nonregular median, not a first-order term omitted by Theorem~\ref{thm:regular}.

\section{Numerical evidence}
\label{sec:simulation}
The experiments use IID pairs and nominal 95\% untruncated Wald intervals with the paired influence standard deviation divided by $\sqrt n$. Tables report Wilson intervals for Monte Carlo uncertainty \citep{morris2019}. Supplement S2 gives the complete designs, seed maps, solvers and tables. Every design cell uses its specified random stream; comparisons of fitting stages or interval methods use the same datasets.

\subsection{Reference fitting and scale collapse}
\label{sec:scalecollapse}
Each $(\tau,n)$ cell contains 2,000 datasets from the shared-sign model \eqref{eq:sharedsign}. Each dataset is analyzed with four reference constructions, which fit one more step of the reference chain at a time.
\begin{description}
\item[Fixed reference (Stage 1).] $T_X=T_Y=0$, the population references.
\item[Fixed scale (Stage 2).] Huber locations fitted at the population
scale $s=k$.
\item[Fixed median (Stage 3).] The median fixed at its population value
zero, with the MAD and the Huber location fitted.
\item[Full fit (Stage 4).] The complete median--MAD--Huber chain.
\end{description}
Table~\ref{tab:staged} shows Stages 1, 2 and 4. At $\tau=.10$, Stage 3 coincides with Stage 2 to numerical precision, for the reason given below. Table~\ref{tab:stages_full} reports all four stages at both values of $\tau$.

Each stage is tested with two standard errors, both computed from influence values as in \eqref{eq:variance}. The direct-only SE uses the influence of the sample correlation of the fitted profiles $\widehat a_i,\widehat b_i$, treating the fitted references as known constants. It is the usual delta-method SE of a Pearson correlation, applied to the fitted profiles. The stage-aware SE adds the reference terms $\widehat\gamma_X\widehat{\IF}_{T_X}+\widehat\gamma_Y\widehat{\IF}_{T_Y}$ for the steps fitted at that stage: none at Stage 1, the Huber score at Stage 2, the MAD as well at Stage 3, and the full chain at Stage 4 (S2.2). The two SEs coincide at Stage 1, and their difference shows how much reference estimation adds. For the nonregular full fit, the stage-aware formula evaluates the complete IF derived for regular laws. Its rejection frequencies describe the procedure's behavior in this model, without a theorem-based size interpretation.
\begin{table}[htbp]
\centering\small
\caption{Shared-sign model at $\tau=.10$, with 2,000 paired datasets per cell. Rejection uses $|\widehat\rho_{\mathrm P}/\widehat{\rm SE}|>z_{.975}$, with the stage-aware or the direct-only SE. The Wilson interval is for the stage-aware frequency. The fixed-median stage (Stage 3) agrees with the fixed-scale stage to numerical precision and is shown in Table~\ref{tab:stages_full}.}
\label{tab:staged}
\begin{tabular}{rlrccc}
\toprule
$n$ & References & Mean $\rhophat$ & Stage-aware & 95\% Wilson & Direct-only\\
\midrule
80 & Fixed reference & 0.0006 & 0.0720 & [0.0615, 0.0842] & 0.0720 \\
80 & Fixed scale & 0.3804 & 0.2235 & [0.2058, 0.2423] & 0.6785 \\
80 & Full fit & 0.8207 & 0.7550 & [0.7357, 0.7733] & 0.9035 \\
640 & Fixed reference & -0.0006 & 0.0525 & [0.0436, 0.0632] & 0.0525 \\
640 & Fixed scale & 0.1117 & 0.0330 & [0.0260, 0.0418] & 0.4875 \\
640 & Full fit & 0.6306 & 0.5510 & [0.5291, 0.5727] & 0.8270 \\
\bottomrule
\end{tabular}
\end{table}

At $\tau=.10$, Stages 2 and 3 give identical results, and the reason is algebraic. The observations lie close to $\pm1$, so every residual satisfies $|W_i-\widehat T|<cs$, both at $s=k$ and at the fitted MAD scale, which stays close to $k$. No observation is clipped. The Huber equation is then linear, and its root is the sample mean at either scale, so the two stages have the same locations. Without clipping, $\widehat B$ equals the empirical Huber score at the root, which is zero. The scale term of \eqref{eq:IFhuber} therefore vanishes, and the two stage-aware SEs also agree. This is the sample counterpart of $B=0$ in Section~\ref{sec:failure}, but here it follows from the absence of clipping rather than from symmetry. Across the 4,000 paired stage comparisons, the largest difference in locations, correlations or stage-aware SEs is $2.11\times10^{-15}$.

In every fitted stage, the stage-aware test rejects less often than the direct-only test. This is the expected direction. Section~\ref{sec:failure} shows that the reference errors are nearly equal across margins and enter the profile covariance directly. They are a major source of variability, and the direct-only SE omits them. In the fixed-scale stage, the median direct-only SE is $.087$ at $n=80$ and $.038$ at $n=640$, whereas the Monte Carlo standard deviation of $\rhophat$ is $.292$ and $.130$. The median stage-aware SE is $.496$ and $.184$. With the reference terms included, the fixed-scale rejection frequency falls from $.2235$ to $.0330$ as $n$ grows, as the mean $\rhophat$ shrinks with $n\tau^2$.

The full fit behaves differently. At $n=80$ and $640$, the mean absolute sample median, averaged over both margins, is $.782$ and $.795$, and the mean fitted scale is $.535$ and $.618$, against population values zero and $1.4826$. These values confirm the mechanism of Section~\ref{sec:failure}. The median sits in the majority cluster, the MAD about it is small, and the mean active fraction $n^{-1}\sum_i\ind{|(W_i-\widehat T)/\widehat s|<c}$ is only $.473$ and $.372$, so most observations are clipped. The fitted locations have correlations $.985$ and $.987$ across replications. The mean fitted profile correlation rises from $.380$ in the fixed-scale stage to $.821$ in the full fit at $n=80$, and from $.112$ to $.631$ at $n=640$.

In the full fit, neither SE is reliable. The estimate is large in most datasets, with median $.957$ at $n=80$ and $.827$ at $n=640$, and its Monte Carlo standard deviation is $.305$ and $.363$. Both SEs are mostly much smaller. The median stage-aware SE is $.055$ and $.133$, and the median direct-only SE is $.007$ and $.010$. The stage-aware SE also varies widely across datasets and does not shrink as $n$ grows. Its reference terms, including the median and MAD influences, are evaluated outside the regular setting for which they were derived. The stage-aware test rejects less often than the direct-only test only because its SE is larger. Its drop from $.755$ to $.551$ between $n=80$ and $640$ reflects a smaller estimate and a larger SE, not improving calibration.

For $\tau=.40$, the absolute median remains displaced ($.524$ and $.445$), while the fitted scale averages $1.478$ and $1.592$, and the mean active fractions are $.943$ and $.971$. The full fit then stays close to the fixed-scale fit, and its stage-aware rejection frequencies are $.0430$ and $.0505$, against $.1780$ and $.0770$ for the direct-only test. The contrast supports a mechanism involving tight clusters and little density near the center. It does not establish necessary conditions for distortion. Table~\ref{tab:mechanism} reports these summaries and active fractions. Two IRLS full fits had detectable root discrepancies; recomputing their roots and complete IFs left both rejection decisions unchanged (S2.2).

\subsection{Regular laws: Gaussian benchmark and skew margins}
\label{sec:regular}
The laws in this subsection satisfy the regularity conditions of Section~\ref{sec:inference}. The weak-null laws are a normal-margin shared-sign model, independent $t_5$ margins, and independent lognormal/Gamma margins, with 1,000 datasets per cell. The nonzero skew laws have bivariate normal log values with marginal log-SD $.6$ or $.3$ and latent correlation $.4$, with 2,000 datasets per cell. The Gaussian benchmark uses 1,000 datasets at each $r=.5,.8$ and $n=160,640,2560$, with population target
\begin{equation}
\rhop(r)=\frac{\sqrt{1-r^2}+r\arcsin(r)-1}{\pi/2-1}.
\label{eq:gaussiantruth}
\end{equation}
\begin{table}[htbp]
\centering\small
\caption{Regular-law checks. The first four rows are rejection probabilities at the zero-profile-correlation null (nominal .05; 1,000 datasets each). The other rows are coverage (nominal .95): 2,000 datasets per lognormal cell, 1,000 per Gaussian cell. Null and log-SD 0.6 fits use the IRLS solver; log-SD 0.3 and Gaussian fits use the residual-checked solver. All rows use the complete paired IF.}
\label{tab:regular}
\begin{tabular}{lrcc}
\toprule
Law & $n$ & Rejection / coverage & 95\% Wilson\\
\midrule
Normal shared sign & 640 & 0.0440 & [0.0329, 0.0586] \\
Independent $t_5$ & 640 & 0.0590 & [0.0460, 0.0754] \\
Independent strong skew & 640 & 0.1220 & [0.1031, 0.1437] \\
Independent strong skew & 2560 & 0.0820 & [0.0666, 0.1006] \\
Lognormal log-SD $0.6$ & 160 & 0.8580 & [0.8420, 0.8726] \\
Lognormal log-SD $0.6$ & 640 & 0.9115 & [0.8983, 0.9232] \\
Lognormal log-SD $0.6$ & 2560 & 0.9270 & [0.9148, 0.9376] \\
Lognormal log-SD $0.3$ & 160 & 0.9045 & [0.8908, 0.9166] \\
Lognormal log-SD $0.3$ & 640 & 0.9355 & [0.9239, 0.9455] \\
Lognormal log-SD $0.3$ & 2560 & 0.9365 & [0.9250, 0.9464] \\
Bivariate normal $r=0.5$ & 160 & 0.9390 & [0.9224, 0.9522] \\
Bivariate normal $r=0.5$ & 640 & 0.9360 & [0.9191, 0.9496] \\
Bivariate normal $r=0.5$ & 2560 & 0.9440 & [0.9280, 0.9566] \\
Bivariate normal $r=0.8$ & 160 & 0.9370 & [0.9202, 0.9505] \\
Bivariate normal $r=0.8$ & 640 & 0.9460 & [0.9302, 0.9584] \\
Bivariate normal $r=0.8$ & 2560 & 0.9460 & [0.9302, 0.9584] \\
\bottomrule
\end{tabular}
\end{table}

The Gaussian benchmark is the most favorable regular case with a nonzero target. Joint central symmetry gives zero population references and zero reference coefficients, so reference estimation has no first-order effect. The profiles $|X|,|Y|$ are half-normal, however, so the benchmark retains profile skewness, and it does not remove finite-sample reference fitting. All six coverage estimates lie between $.936$ and $.946$, slightly below $.95$. Monte Carlo error does not separate most of them from $.95$: five of the six Wilson intervals contain $.95$, and the sixth, at $r=.5$ and $n=640$, ends at $.9496$. The consistent direction suggests a small common shortfall. Across the six equally replicated cells, pooled coverage is $5648/6000=.9413$, with descriptive Wilson interval $[.9351,.9470]$. This pooled value estimates the average coverage over these six cells, not the coverage of any single setting. Mean SE divided by empirical SD ranges from $.963$ to $1.011$ (Table~\ref{tab:gaussian}), so the SE is close to the sampling SD. These coverage estimates are well above the strongest lognormal cells and similar to the log-SD $.3$ cells at $n\ge640$.

The first four rows of Table~\ref{tab:regular} are null rejection frequencies. A two-sided level-$.05$ Wald test of $\rhop=0$ rejects exactly when the 95\% Wald interval excludes zero, so each null rejection frequency is one minus the coverage of the interval at the null value. Rejection at $n=640$ is $.044$ for the normal shared-sign law and $.059$ for independent $t_5$ margins, both close to $.05$. The independent strong-skew law, with lognormal log-SD $1.1$ and Gamma$(.7,1)$ margins, rejects in $.122$ and $.082$ of datasets at $n=640$ and $2560$, so its null coverage is $.878$ and $.918$. At independence the reference weights in $H_0$ vanish (Section~\ref{sec:inference}), so reference estimation has no first-order effect here, although finite-sample effects of reference fitting are not excluded. The excess is consistent with a slow normal approximation for the studentized statistic when the profiles are strongly skewed, and it shrinks as $n$ grows. The lognormal coverage rows show the same pattern at nonzero targets.

For the lognormal laws, all six complete-IF coverage intervals in Table~\ref{tab:regular} exclude $.95$. At log-SD $.6$ the target is approximately $.193475$. For $n=160,640,2560$, population-reference \mbox{oracle} coverage is $.8485,.9050,.9290$, compared with $.8580,.9115,.9270$ for the full fitted-reference IF. Fixing both population references therefore leaves substantial undercoverage in these designs. At $n=160$ and $640$, oracle coverage is even lower than with estimated references. The interval-calibration problem persists with known references.

Known references do not help because reference estimation adds almost nothing to the asymptotic variance in these laws, even though the population reference coefficients are nonzero ($-.150$ at log-SD $.6$ and $-.290$ at log-SD $.3$). Write $\IF_\rho=\IF_{\rho,\mathrm{direct}}+R$ with $R=\gamma_X\IF_{T_X}+\gamma_Y\IF_{T_Y}$ (S1.4). Then
\[
V_\rho=\Var(\IF_{\rho,\mathrm{direct}})+\Var(R)
+2\Cov(\IF_{\rho,\mathrm{direct}},R).
\]
At log-SD $.6$ the reference terms alone add $\Var(R)=.030$, but they are negatively correlated with the direct term, and $2\Cov=-.035$ offsets them. The complete variance $2.930$ is therefore within $0.2\%$ of the direct variance $2.935$. At log-SD $.3$ the two differ by less than $0.5\%$ (S2.3). As a result, the complete-IF and direct-only SEs are nearly equal, their coverages differ by at most $.0055$, and estimating the references costs essentially nothing. The oracle comparisons and standard-error diagnostics point to studentization as an important source of undercoverage in these lognormal designs. At $n=160$ the mean SE is $16\%$ below the empirical SD (Table~\ref{tab:skew_6}), and Section~\ref{sec:tails} shows that the misses are unbalanced between the two tails.

\subsection{Tail errors and alternative intervals}
\label{sec:tails}
For a nominal 95\% interval, each tail should miss in $2.5\%$ of datasets. In the log-SD $.6$, $n=2560$ cell, $5.95\%$ of Wald intervals lie wholly below the target and $1.35\%$ wholly above it, and the same imbalance appears in every skew cell (Table~\ref{tab:tails}). The studentized statistic falls below the lower normal cutoff more often than it exceeds the upper cutoff. The likely source is the dependence between the estimate and its SE. Across the log-SD $.6$ datasets, their correlation is between $.55$ and $.60$ at each sample size. When $\rhophat$ falls below the target, its SE also tends to be small, so the interval is too short to reach the target. Replacing the estimated SE by the population asymptotic SE, which removes both the randomness of the SE and its dependence on the estimate, raises coverage to $.9675$, $.9590$ and $.9580$ (S2.3). These are empirical diagnostics, not a higher-order expansion.

A Fisher transformation of the same estimate and complete-IF SE gives
\[
\tanh\left[\operatorname{artanh}(\rhophat)\pm z_{.975}\,
\frac{\widehat{\rm SE}}{1-\rhophat^2}\right].
\]
The formula uses the complete-IF SE rather than the bivariate-normal Pearson value $1/\sqrt{n-3}$. On the same estimates and SEs, its coverage for log-SD $.6$ is $.8695$, $.9145$ and $.9285$, against $.8580$, $.9115$ and $.9270$ for the Wald interval. The improvement is small, for two reasons. Near the target $.19$ the transformation is almost linear, with derivative $1/(1-\rhop^2)\approx1.04$ at the target, so it changes the interval little. It also transforms the SE only by the delta-method factor $1/(1-\rhophat^2)$. This rescaling does not explicitly correct the asymmetric tails of the studentized statistic, which the diagnostics above relate to the dependence between the estimate and its SE.

Interval distortion for ordinary correlation under nonnormal sampling is well documented \citep{bishara2017,bishara2018}. Those corrections address observed pairs. Fitted profiles also require propagating the reference chain. Because the difficulty lies in the joint behavior of the estimate and its SE, a natural candidate is a paired bootstrap-$t$. It resamples observed pairs, refits the median/MAD/Huber references and densities, recomputes the complete SE, and inverts quantiles of $(\widehat\rho^*_{\mathrm P}-\rhophat)/\widehat{\rm SE}^*$, whose distribution reflects that joint behavior. This follows the studentized-bootstrap principle \citep{hall1992}, although its higher-order accuracy has not been established for the nonsmooth reference chain. Every resample refits the complete chain, so an interval with $B$ resamples requires $B+1$ complete fits, $1{,}000$ times the cost of the Wald interval for $B=999$. The companion code implements the procedure. If a refit fails, it returns no interval rather than discarding that resample, because discarding failed resamples would condition the bootstrap distribution on successful fits. Coverage validation of the procedure remains future work.

\section{Discussion}
\label{sec:discussion}
Fitting the references is part of estimating $\rhop$, not a preprocessing step. The complete influence function shows every first-order route by which the estimated medians, MADs and Huber locations change $\rhophat$. Its variance keeps the covariances between these routes and the direct profile moments, because both margins come from the same units. The shared-sign example shows what can happen outside this theory. When the signs are unbalanced, the sample median moves into the majority cluster, the fitted scale shrinks, and the two references move together. Independent population radii then produce a large fitted correlation. The regular-law experiments show a separate problem. Under strong skewness, Wald intervals undercover even when the references are known, and diagnostics point to dependence between the estimate and its SE.

For an application, the first question is scientific: whether unsigned departures from a reference address the question, and whether a Huber location is a meaningful reference for each margin. When $\rhophat$ is reported, the two fitted references and scales should be reported with it, because they show what counted as a departure. The active fraction, the share of observations that the Huber score does not clip, is also informative. In the shared-sign example, the collapsed scale came with a low active fraction. Reporting both can reveal that mechanism, although neither provides a general regularity test or a universal cutoff. Numerical checks do not settle accuracy either. A small Huber score residual shows that the roots were computed correctly, not that the Wald interval is accurate. With strongly skewed profiles, Sections~\ref{sec:regular} and~\ref{sec:tails} show undercoverage even at $n=2560$. Finally, the theory requires the pairs to be independent sampling units.

\paragraph{Scope and limitations.}
The theory is pointwise. It describes large-sample behavior at one fixed law that meets the regularity conditions, and it gives no guarantee at a fixed sample size or uniformly over a class of laws. The shared-sign model violates the median condition R2, so the rejection frequencies reported there describe the regular-law formula applied outside its conditions, not the size of a valid test. A zero value of $\rhop$ means only that the two distances are uncorrelated, not that $X$ and $Y$ are independent, as the shared-sign model shows. The Huber reference limits the influence of outlying observations on the reference, but the distances themselves are unbounded, so a few extreme pairs can still move $\rhophat$ substantially. The simulations also leave one case untested. In the Gaussian benchmark the reference coefficients are zero, and in the lognormal laws they are nonzero but change the asymptotic variance by less than $0.5\%$. No design here has a nonzero target in which reference estimation changes the variance substantially while the interval is otherwise accurate. Such a design would show the complete influence function correcting a variance that the direct-only SE gets wrong. For skewed laws, the Fisher transformation changes coverage little, and the paired bootstrap-$t$ has not yet been validated.

The main open problems are an interval that stays accurate for strongly skewed profiles, theory for dependent sampling units, and an application to real data. The central point extends beyond $\rhop$. Whenever a statistic is computed from departures from fitted references, the references are part of the estimator. Their estimation can change the statistic's variance and, as the shared-sign example shows, can even create association that the population does not have. Inference for such statistics should carry the reference fit through, as the complete influence function does here, and report enough about that fit for readers to judge whether it behaved regularly.

\section*{Code and reproducibility}
The companion repository provides the numerical-table entry point, environment versions, record-level checks and simulation commands in \texttt{REPRODUCE.md}. The versioned snapshot used here is linked below.\footnote{\url{https://github.com/Y36366363/rho_p/tree/v1.0.1}} The focused Python interface is \texttt{src.rho\_profile.infer}; its default checks the empirical Huber score residual in both margins. It reports invalid or degenerate fits explicitly and requires $n\ge12$, a software guard rather than a sample size for accurate normal approximation. Each simulation design uses the solver specified in S2.2.

\section*{Use of AI tools}
AI tools (ChatGPT and Claude) were used in preparing this paper and its code. A working draft of the main text was produced with AI assistance, and the first author then checked and rewrote it sentence by sentence. The supplement, including the proofs, also began as an AI-assisted draft. The first author then re-derived every formula and proof step by hand, compared each derivation with the text and, where the step has code, checked the implementation line by line. In this verification, AI was used only after each derivation was complete, to transcribe the handwritten pages into \LaTeX, to review each step and to run additional numerical checks. The verification found no error in the formulas, proofs or stated conditions, and the text corrections it identified are included in this version. Part of the simulation and test code was written with AI tools, which also helped to organize the companion repository. The result records and tables were generated by running this code. The handwritten derivations and the verification report are available in the companion repository.\footnote{\url{https://github.com/Y36366363/rho_p/tree/v1.0.2/verification}} The authors take full responsibility for the content of the paper.

\clearpage
\appendix
\renewcommand{\thesection}{S\arabic{section}}
\setcounter{section}{0}
\setcounter{table}{0}
\renewcommand{\thetable}{S\arabic{table}}
\section{Full regularity conditions and proofs}
\label{app:regular}
This supplement proves the paired Bahadur/Z-estimation expansion, the complete studentizer's consistency, and the reduced-moment null result. Write $Pf=\E f(Z)$, $P_n f=n^{-1}\sum_i f(Z_i)$, and $\mathbb G_n=\sqrt n(P_n-P)$. For an event $\mathcal E$, write $\Prob(\mathcal E)$; $Pg$ denotes expectation.
\subsection*{S1.0 Regularity conditions}

\begin{description}
\item[R1: Sampling.]
The pairs $Z_i=(X_i,Y_i)$ are IID.

\item[R2: Quantile regularity.]
Each marginal median is unique, the raw MAD is positive, and the marginal density is continuous and strictly positive in neighborhoods of $m$, $m-d$, and $m+d$.

\item[R3: Huber and profile nondegeneracy.]
Each population Huber root is unique, $A=\Prob(|\zeta|<c)>0$, and there is no mass at the reference or clipping boundaries. Both profile variances and $V_\rho$ are positive.

\item[R4: Moments.]
For some $\eta>0$,
\[
\E\{a^{4+\eta}+b^{4+\eta}+(ab)^{2+\eta}\}<\infty.
\]
These are sufficient conditions for the general nonzero-correlation theorem, not claimed to be minimal.

\item[R5: Empirical fitting and density estimation.]
Selected empirical nuisance roots are measurable and consistent, use the stated midpoint convention, and satisfy the Huber score equation exactly or with residual $\op(n^{-1/2})$. Density plug-ins are uniformly consistent on fixed neighborhoods of the required boundaries.

\item[R6: Local empirical-process control.]
On deterministic compact neighborhoods of the population nuisance parameters, the relevant indicator, Huber-score, absolute-residual, squared-residual, paired-product, and weighted-sign classes are Donsker where used at root-$n$ scale. The component and finite influence-function classes have square-integrable envelopes and are continuous in the required $L_2(P)$ semimetric at the population nuisance values. Their localized influence-function closure and squared closure are Glivenko--Cantelli where used for empirical variance consistency; the squared closure requires only an integrable envelope.

Fitted scalar coefficients are included in the localization.
\end{description}

R1--R6 are the assumptions of Theorem~\ref{thm:regular}. Lemma~\ref{lem:profileclasses} verifies the deterministic class conditions from the primitive law and moment assumptions. Corollary~\ref{cor:implementedregular} then obtains R5 and coefficient localization for the specified procedure; its proof does not assume the conclusion of the class verification. Estimated-function empirical-process theory supplies the substitution step \citep{vdvwellner2007}, and S1.5 proves the needed local Gaussian-KDE consistency, including the random sample-SD bandwidth. A fixed solver tolerance or iteration cap alone does not establish R5.
\subsection*{S1.1 Quantile conventions and expansions}

For even sample size the median is the average of the two central order statistics. The MAD applies that same convention to deviations from the sample midpoint median. For odd size the middle order statistic is used. There is no finite-sample correction to the raw MAD; the fixed factor \(k=1.4826\) is applied afterward. The argument follows the weak Bahadur route for medians and MADs studied by \citet{mazumder2009}; the steps below address the stated midpoint convention. Sample quantiles need not solve indicator equations exactly.

For a margin put \(f_0=f(m)\), \(f_+=f(m+d)\), and \(f_-=f(m-d)\). The paired versions of the marginal Bahadur expansions are

\[
\begin{aligned}
\sqrt n(\widehat m-m)
&=\frac{1}{\sqrt n}\sum_{i=1}^n
\frac{1/2-\ind{W_i\le m}}{f_0}+o_P(1),\\
\sqrt n(\widehat d-d)
&=\frac{1}{\sqrt n}\sum_{i=1}^n
\frac{1/2-\ind{|W_i-m|\le d}-(f_+-f_-)\IF_m(W_i)}{f_++f_-}
+o_P(1).
\end{aligned}
\]

Each marginal remainder is negligible jointly because there are only two margins. Their leading sums are paired and may be correlated. Positive continuous boundary densities supply the local quantile identification needed for these expansions. The midpoint convention is not silently replaced by a lower empirical quantile. For consistency, let $d_n(m)$ be the sample midpoint median of $|W_i-m|$. The order-statistic Lipschitz bound gives
\[
|\widehat d-d_n(m)|\le|\widehat m-m|.
\]
Uniqueness and local positive density give consistency of both fixed-center sample quantiles; hence $\widehat m\to_Pm$ and $\widehat d\to_Pd$. This argument precedes all Huber fitting and empirical-process substitution.

The argument is an IID paired Bahadur/Z-estimation route, rather than a claim of differentiability in an unspecified topology on all laws. By consistency, with probability tending to one the fitted median and the two fitted MAD boundaries lie in their respective atom-free density neighborhoods. On this event the midpoint quantile indicator scores have residuals of order $n^{-1}$; the possible midpoint-induced tie between central absolute deviations changes only the bound's constant. Indeed, two observations can share a nonzero absolute deviation only by coinciding or lying on opposite sides of the fitted median. In the local atom-free boundary neighborhoods observations are distinct almost surely, so a boundary tie has multiplicity at most two. Counting observations below the middle order statistics therefore gives an $O(n^{-1})$ quantile-score residual. Write $F_{\mathrm{abs}}(m,d)=P\ind{|W-m|\le d}$. Its derivative at the population values is $(f_+-f_-,f_++f_-)$. Consistency, the interval-class stochastic equicontinuity in S1.3, and the positive quantile slopes first imply the root-$n$ rate, and then the two displayed expansions. In particular, the MAD equation contains the median displacement before solving for the MAD displacement. Applying these equations jointly to the two margins uses a finite stack of IID paired scores; it does not assume independent marginal fits. For clarity, if $\Delta=(\widehat m-m,\widehat d-d)^\top$, the two score equations and local stochastic equicontinuity give
\[
\begin{pmatrix}f_0&0\\ f_+-f_-&f_++f_-\end{pmatrix}\Delta
=O_P(n^{-1/2})+o_P(\|\Delta\|).
\]
The matrix is nonsingular. Consistency lets the last term be absorbed, so $\Delta=O_P(n^{-1/2})$; substituting this rate yields the displayed linear representations.

\subsection*{S1.2 Huber equation and the paired score system}

Use the following fixed estimating-equation normalization, with \(\theta_W=(m_W,d_W,T_W)^\top\):

\[
\xi_W(w;\theta_W)=
\begin{pmatrix}
\ind{w\le m_W}-1/2\\
\ind{|w-m_W|\le d_W}-1/2\\
\psi_c\{(w-T_W)/(kd_W)\}
\end{pmatrix}.
\]

Let \(\zeta=(W-T)/(kd)\), \(A=\Prob(|\zeta|<c)\), and \(B=\E\{\zeta\ind{|\zeta|<c}\}\). The population derivative in the unscaled coordinates is

\[
J_{0W}=\begin{pmatrix}
f_0&0&0\\
f_+-f_-&f_++f_-&0\\
0&-B/d&-A/(kd)
\end{pmatrix}.
\]

The Huber equation is differentiable in \((T,s)\) at the population values: \(\partial_T P\psi_c=-A/s\) and \(\partial_s P\psi_c=-B/s\). The score is bounded and locally Lipschitz in location and positive scale. Boundary no-mass conditions justify the displayed derivatives. Consistency, local stochastic equicontinuity (S1.3), the MAD expansion, and \(P_n\psi_c\{(W-\widehat T)/(k\widehat d)\}=o_P(n^{-1/2})\) first give the root-n rate from the nonzero location derivative, then

\[
\sqrt n(\widehat T-T)=\frac{1}{\sqrt n}\sum_i
\left[\frac{s}{A}\psi_c\{(W_i-T)/s\}
-\frac{B}{A}k\IF_d(W_i)\right]+o_P(1).
\]

The raw-MAD and scaled-MAD coordinates must not be interchanged. Writing $q(T,d)=P\psi_c\{(W-T)/(kd)\}$ gives
\[
0=\psi_c\{(w-T)/(kd)\}-\frac{A}{kd}\IF_T(w)-\frac Bd\IF_d(w).
\]
Equivalently, with $s=kd$, the last term is $-(B/s)\IF_s(w)$, where $\IF_s=k\IF_d$. Consequently the physical derivative rows are $(0,-B/d,-A/(kd))$ in $(m,d,T)$ and $(0,-B/s,-A/s)$ in $(m,s,T)$. Both coordinate systems yield \eqref{eq:IFhuber}. To justify the location rate before expanding, put $\Delta_T=\widehat T-T$ and $\Delta_s=\widehat s-s$. The bounded-score empirical process and differentiability imply
\[
\frac A s\Delta_T
=O_P(n^{-1/2})-\frac B s\Delta_s
  +o_P(|\Delta_T|+|\Delta_s|).
\]
Since $\Delta_s=O_P(n^{-1/2})$ and $A/s>0$, consistency absorbs the remainder and gives $\Delta_T=O_P(n^{-1/2})$. This rate is derived before using the linear representation, rather than assumed within it. The quantile scores have mean zero at the continuous population boundaries, and $P\psi_c=0$; all three nuisance influences are centered.

Define \(\xi_{XY}(Z)=(\xi_X(X)^\top,\xi_Y(Y)^\top)^\top\) and \(\Omega_{XY}=\E(\xi_{XY}\xi_{XY}^\top)\). The mean score is zero. The derivative is \(J_{0,XY}=\operatorname{diag}(J_{0X},J_{0Y})\), but \(\Omega_{XY}\) is generally not block diagonal. Thus

\[
\sqrt n(\widehat\theta_{XY}-\theta_{XY})
=-J_{0,XY}^{-1}\frac{1}{\sqrt n}\sum_i\xi_{XY}(Z_i)+o_P(1).
\]

\subsection*{S1.3 Verification of the local empirical-process classes}

\begin{lemma}[Local classes for the reference construction]
\label{lem:profileclasses}
Under R1--R4, on deterministic compact parameter sets with positive scales and denominators bounded away from zero, the indicator, clipped-score, radius, squared-radius, paired-product and weighted-sign classes used below have the stated covering bounds and $L_2(P)$ continuity at the population parameters. Their finite scalar influence-function closure has an $L_2(P)$ envelope, and its squared closure is Glivenko--Cantelli with an $L_1(P)$ envelope. Consistent fitted scalar coefficients localize to these sets with probability tending to one. Thus the construction satisfies R6 whenever the fitted quantities in R5 are consistent.
\end{lemma}
\begin{proof} Use a compact neighborhood with \(|T_X|,|T_Y|\le K_T\) and \(d\ge d_0>0\). Supremum statements use outer probability when needed. Half-line classes
can be enlarged to their standard measurable VC classes; for signs use differences of two independently indexed half-lines. This enlargement preserves the zero-at-equality convention without assuming that rational thresholds alone pointwise approximate that convention. The finite VC/Euclidean covering classes below provide the corresponding measurable majorants. Norms in this section are population norms unless \(P_n\) is written explicitly.

\textbf{Indicators and signs.} Half-lines and intervals are VC set classes. The classes \(\ind{w\le t}\), \(\ind{|w-m|\le d}\), and \(\ind{|w-T|<ckd}\) therefore have polynomial covering numbers with envelope one. With $\operatorname{sign}(0)=0$, write $\operatorname{sign}(w-t)=\ind{w>t}-\ind{w<t}$. Both strict half-line indicator classes are VC, so finite-sum closure handles the equality convention exactly, including when $t$ is estimated from the sample.

\textbf{Clipped and active scores.} Write $g_{t,s}(w)=\psi_c\{(w-t)/s\}$, with $s=kd\ge s_{\min}>0$. Its envelope is the constant $c$, and uniformly in $w$,
\[
|g_{t,s}(w)-g_{t',s'}(w)|
\le \frac{|t-t'|+c|s-s'|}{s_{\min}}.
\]
The location bound follows from the 1-Lipschitz clipping map. For the scale bound, suppose $s\le s'$ and split $|w-t'|$ at $cs$ and $cs'$; the bound holds on the linear, transition and saturated pieces, including the knots. Thus differentiability at a clipping knot is unnecessary. Parameter grids give a finite-dimensional Lipschitz class. The active score \(u\ind{|u|<c}\) is bounded by \(c\) but jumps at its knots. On each of the finitely many regions separated by \(T\pm ckd\), its subgraph inequalities become linear inequalities after multiplication by the positive \(kd\). Their finite unions and intersections have finite VC dimension. No mass at the limiting knots gives \(L_2(P)\) continuity.

\textbf{Translated radii and moments.} The following pointwise bounds establish Euclidean parameter covers with the indicated envelopes:

\[
\begin{aligned}
\big||x-t|-|x-t'|\big|&\le |t-t'|,\\
|(x-t)^2-(x-t')^2|&\le |t-t'|(2|x|+2K_T),\\
\big||x-t||y-u|-|x-t'||y-u'|\big|
&\le |t-t'|(|y|+K_T)+|u-u'|(|x|+K_T).
\end{aligned}
\]

Envelopes are \(|X|+K_T\), \((|X|+K_T)^2\), and \((|X|+K_T)(|Y|+K_T)\), respectively. The general-correlation moments in R4 make these square integrable. For the reduced three-moment vector used at the null and for \(C\), omit the squared-radius classes; the reduced moments in S1.6 suffice.

\textbf{Weighted moving signs.} For example, \(\operatorname{sign}(x-t)|y-u|\) has envelope \(|Y|+K_T\). Partition its subgraph by the three cases $x<t$, $x=t$, and $x>t$, and by $y\le u$ or $y>u$. The equality piece is identically zero; on the remaining pieces the function is one of $y-u,u-y,-(y-u),-(u-y)$. The subgraph is a finite Boolean combination of half-spaces in \((x,y,z)\); consequently the class has polynomial VC covers. Its continuity at \((T_X,T_Y)\) follows from dominated convergence: the squared difference is bounded by a constant times \(1+Y^2\), and pointwise convergence fails only at the probability-zero moving-sign boundary. The other margin is identical with X and Y interchanged. Dependence within a pair does not invalidate domination.

More explicitly, set $b_0=|Y-u_0|$. Uniformly over $|t-t_0|,|u-u_0|\le\delta$, the weighted-sign difference has squared $L_2(P)$ norm bounded by
\[
2\delta^2+8\E\{b_0^2\ind{|X-t_0|\le\delta}\}.
\]
Indeed its absolute value is at most $|u-u_0|+2b_0\ind{|X-t_0|\le|t-t_0|}$. Finite $\E b_0^2$ and $\Prob(X=t_0)=0$ make the bound vanish. This is uniform local continuity and uses no independence between $X$ and $Y$.

\textbf{Finite IF closure and random coefficients.} Treat every fitted scalar coefficient (density evaluations, A, B, moments, and smooth ratios) as an additional coordinate in a deterministic compact set containing its limit. Denominators are bounded away from zero on that set. Finite sums of the classes above and multiplication by bounded scalar coefficients retain polynomial entropy: cover each summand at accuracy proportional to the desired total accuracy and take the product of the finitely many covers. This argument does not assert that arbitrary products of unbounded Donsker classes are Donsker.

The compact coefficient set can be chosen with its limiting coefficient vector in the interior, so simultaneous coefficient consistency places the fitted vector there with probability tending to one. Independence from the sample is unnecessary. Component covers and coefficient covers control a finite sum by summing their approximation errors. Together with the uniform boundary bound above, this supplies the localized $L_2(P)$ continuity required for random-index substitution, rather than just pointwise convergence at a fixed observation.

For the full IF an envelope is \(F_{\mathrm{env}}=C_{\mathrm{env}}(1+|X|+|Y|+X^2+Y^2+|XY|)\); for the reduced IF omit X-squared and Y-squared. The appropriate moment condition gives \(PF_{\mathrm{env}}^2<\infty\). Explicitly, for each class $\mathcal F$ above with its stated envelope $F$, there are constants $C_{\mathrm{ent}}\ge1$ and $v<\infty$ such that
\[
\sup_Q N(\epsilon\|F\|_{Q,2},\mathcal F,L_2(Q))
\le C_{\mathrm{ent}}\epsilon^{-v},\quad 0<\epsilon<1,
\qquad
\int_0^1\sqrt{\log(C_{\mathrm{ent}}\epsilon^{-v})}\,d\epsilon<\infty,
\]
where $Q$ ranges over finitely supported probability measures (zero-norm cases are trivial). Together with $PF^2<\infty$, these entropy bounds give the needed Donsker conclusion. They also give Glivenko--Cantelli control. To handle the squared IF class, truncate all influences to \([-L,L]\), use the Lipschitz square map there, and bound the discarded tails uniformly by \(F_{\mathrm{env}}^2\ind{F_{\mathrm{env}}>L}\). Its population expectation tends to zero; for each fixed L its empirical mean converges by the ordinary law of large numbers. Taking $n\to\infty$ first for each fixed $L$, then $L\to\infty$, proves the squared-class GC assertion with an integrable envelope, without requiring an eighth moment.

These are the VC/Euclidean entropy and closure routes of \citet{vdvwellner1996} and \citet{vdv1998}. After localization and the displayed \(L_2(P)\) continuity, estimated-function stochastic equicontinuity gives \(\mathbb G_n(f_{\widehat\theta}-f_{\theta_0})=o_P(1)\) \citep[Theorem~2.1]{vdvwellner2007}. These deterministic class bounds do not presuppose a fitted root's consistency. After consistent fits and coefficients have been obtained, they supply R6 for the estimator. The IF envelope is in $L_2(P)$; its squared envelope need only be in $L_1(P)$.
\end{proof}

\begin{lemma}[Local random-index substitution]
\label{lem:randomindex}
Let $\mathcal F=\{f_\theta:\theta\in\Theta_0\}$ be a deterministic, measurable/separable $P$-Donsker class and $\theta_0\in\Theta_0$. Suppose
\[
\omega(\delta)=\sup_{\theta\in\Theta_0:\|\theta-\theta_0\|\le\delta}
\|f_\theta-f_{\theta_0}\|_{P,2}\longrightarrow0
\quad(\delta\downarrow0).
\]
For every deterministic $\delta_n\downarrow0$,
\[
\sup_{\theta\in\Theta_0:\|\theta-\theta_0\|\le\delta_n}
|\mathbb G_n(f_\theta-f_{\theta_0})|=o_P(1).
\]
The same conclusion holds at a consistent fitted index $\widehat\theta$ with $\Prob(\widehat\theta\in\Theta_0)\to1$. Independence from the data and a condition on $\sqrt n\delta_n$ are not required.
\end{lemma}
\begin{proof}
Donsker asymptotic equicontinuity in the canonical semimetric $d_P(f,g)=\{\Var_P(f-g)\}^{1/2}\le\|f-g\|_{P,2}$ gives, for every $\epsilon>0$,
\[
\lim_{\delta\downarrow0}\limsup_{n\to\infty}
\Prob^*\!\left\{
\sup_{\theta\in\Theta_0:\|\theta-\theta_0\|\le\delta}
|\mathbb G_n(f_\theta-f_{\theta_0})|>\epsilon\right\}=0.
\]
For fixed $\delta>0$, eventually $\delta_n\le\delta$, proving the first claim by containment. For the fitted index, add the probabilities of $\|\widehat\theta-\theta_0\|>\delta$ and leaving $\Theta_0$, then take $n\to\infty$ followed by $\delta\downarrow0$. Outer probability covers any measurability qualification. The estimated-index conclusion is also \citet[Theorem~2.1]{vdvwellner2007}, with a singleton outer target-index set and their condition (3) supplied by local $L_2(P)$ continuity.
\end{proof}

\paragraph{Auxiliary empirical boundary control.}
For regular fitted moving-sign coefficients, an equivalent direct localization check is useful. If $\E|Z|<\infty$, $\Prob(X=t_0)=0$, $\widehat t\to_Pt_0$, and $b_n\ge0$ with $b_n\to_P0$, then
\[
P_n[|Z|\ind{|X-\widehat t|\le b_n}]=o_P(1).
\]
On $|\widehat t-t_0|+b_n\le\epsilon$, dominate by the fixed-window function $|Z|\ind{|X-t_0|\le\epsilon}$. Its LLN holds by integrability; its expectation tends to zero by dominated convergence. Take $n\to\infty$ first, then $\epsilon\downarrow0$. Neither the fitted center nor the window needs independence from the sample. Taking $Z=b_0^2$ in the weighted-sign inequality above supplies an empirical-norm version for the plug-in argument in S1.5. This auxiliary bound is distinct from the population Taylor remainder in S1.4.

\subsection*{S1.4 Joint moments and the population Taylor remainder}

Put \(a=|X-T_X|\), \(b=|Y-T_Y|\). Away from an atom at the reference, the population derivative of \(P|X-t|\) at \(T_X\) is \(-P\operatorname{sign}(X-T_X)\). One useful remainder bound is

\[
\big||x-T-h|-|x-T|+h\operatorname{sign}(x-T)\big|
\le 2|h|\ind{|x-T|\le |h|}.
\]

Its expectation is \(o(|h|)\). In the paired product the corresponding bound is weighted by b (or a); integrability and no boundary atom imply \(P[b\ind{|X-T_X|\le |h|}]\to0\). For shifts $\delta_X,\delta_Y$ of the two references, the product of the two residual changes is bounded by $|\delta_X\delta_Y|$. The squared-radius expansion is algebraically exact up to the shift squared. With root-n nuisance errors these give \(o_P(n^{-1/2})\) population remainders. S1.3 controls the empirical random-index remainders. Therefore

\[
\sqrt n(\widehat M-M)=n^{-1/2}\sum_i \IF_M(Z_i)+o_P(1),
\quad M=(\nu,\mu_a,\mu_b,q_a,q_b)^\top,
\]

with the complete influences in Section~\ref{sec:inference}. The finite-dimensional correlation map is differentiable at positive profile variances. Its gradient gives \(\IF_\rho=\nabla\rho_{\mathrm P}^\top \IF_M\); R4 makes its variance finite. The IID CLT then proves the unstudentized conclusion of Theorem~\ref{thm:regular}.

Collecting the reference terms in \eqref{eq:fullIF} gives
\[
\IF_\rho=\IF_{\rho,\mathrm{direct}}
 +\gamma_X\IF_{T_X}+\gamma_Y\IF_{T_Y},\qquad
\gamma_X=\frac{-e_X+\mu_b g_X}{D}
 +\rhop\frac{\E(X-T_X)-\mu_a g_X}{v_a},
\]
with $\gamma_Y$ obtained by exchanging the margins. These are the reference coefficients reported in S2.3. A nonzero coefficient need not produce a large difference between full and direct-only total variance because their covariance must also be retained.

\subsection*{S1.5 Density plug-ins and empirical variance consistency}

Uniform density consistency near \(m,m\pm d\), combined with consistent random evaluation points and continuity of f, yields consistency of every plug-in boundary density. For the implemented Gaussian KDE,

\[
\widehat f_h(t)=\frac1{nh}\sum_i\phi\{(W_i-t)/h\},\qquad
\widehat h=1.06\widehat\sigma_W n^{-1/5},
\]

\(\widehat\sigma_W\) is the ordinary sample standard deviation with divisor \(n-1\). Finite nonzero variance gives \(\widehat h/(1.06\sigma_W n^{-1/5})\to_P1\). The following elementary argument verifies the needed random-bandwidth step for this particular kernel; an optimal KDE rate is unnecessary. Let $I$ be a compact interval strictly inside a neighborhood where $f$ is continuous, and put $h_-=c_1n^{-1/5}$, $h_+=c_2n^{-1/5}$ for fixed $0<c_1<c_2$. Write $g_{t,h}(w)=h^{-1}\phi\{(w-t)/h\}$. For $t\in I$ and $h\in[h_-,h_+]$, constants depending only on the Gaussian kernel bound $|g_{t,h}|$ by $C_{\mathrm{ker},0}/h_-$ and both parameter derivatives by $C_{\mathrm{ker},1}/h_-^2$. Take a deterministic rectangular grid of mesh $n^{-2}$ in $(t,h)$; its cardinality is at most a constant times $n^4$. Hoeffding's bounded-variable inequality and a union bound give
\[
\max_{\text{grid}}|(P_n-P)g_{t,h}|
=O_P\!\left(\frac{\sqrt{\log n}}{\sqrt n\,h_-}\right).
\]
The derivative bound extends this to the whole rectangle with error $O(n^{-2}h_-^{-2})$. Both bounds tend to zero, the first being the deliberately crude order $n^{-3/10}\sqrt{\log n}$.

For the bias, choose $\delta>0$ with the closed $\delta$-enlargement of $I$ inside the local density neighborhood. On $|w-t|\le\delta$, uniform continuity bounds $|f(w)-f(t)|$. Outside this interval, the kernel contribution is integrated against the marginal probability law $P_W$ and is bounded by
\[
\sup_{t\in I,\,h\in[h_-,h_+]}
\int_{|w-t|>\delta}g_{t,h}(w)\,dP_W(w)
\le\sup_{h\in[h_-,h_+]}h^{-1}\phi(\delta/h).
\]
The remaining term is bounded by $\sup_I f$ times the corresponding Gaussian tail probability. Both tail bounds vanish. Letting $n$ grow and then $\delta$ decrease proves uniform bias convergence on $I$, without requiring a density away from the local neighborhoods.

Consequently
\[
\sup_{t\in I,\ h\in[h_-,h_+]}|\widehat f_h(t)-f(t)|\to_P0.
\]
Choose the constants so that the consistent sample-SD bandwidth lies in this band with probability tending to one. This proves consistency at the fitted median and MAD boundaries, by applying the argument to three such intervals and using consistency of the evaluation points. No independence between the bandwidth, evaluation points and sample is needed. Uniform-KDE and uniform-in-bandwidth results provide context \citep{gineguillou2002,einmahl2005}, including data-driven bandwidths. The elementary argument here supplies the local consistency required by the implemented Gaussian kernel, without substituting a global bounded-density or uniform-continuity assumption for the local conditions. Analytic and cross-fit options require their own matching conditions and are not the default method in the main studies.

Localize the fitted scalar coefficients as in S1.3. Pointwise convergence outside null boundaries and domination by $F_{\mathrm{env}}$ give \(\|\widehat{\IF}_\rho-\IF_\rho\|_{P,2}=o_P(1)\). For the in-sample variance,

\[
\begin{aligned}
P_n\widehat{\IF}_\rho^2-P\IF_\rho^2
={}&(P_n-P)(\widehat{\IF}_\rho^2-\IF_\rho^2)\\
&+P(\widehat{\IF}_\rho^2-\IF_\rho^2)+(P_n-P)\IF_\rho^2.
\end{aligned}
\]

The terms vanish by squared-class GC, Cauchy--Schwarz and function-norm consistency, and the ordinary LLN, respectively. Likewise, GC for the unsquared class and $L_2(P)$ convergence give $P_n\widehat{\IF}_\rho\to_P P\IF_\rho=0$. Thus subtracting the empirical mean removes a term converging to zero in the second moment. Hence the sample variance of the paired plug-in influences is consistent; Slutsky yields the Wald conclusion.

In particular, let $u_X=\IF_{T_X}$, $u_Y=\IF_{T_Y}$ and let hats denote their fitted versions. The same localized classes give $\|\widehat u_W-u_W\|_{P_n,2}=o_P(1)$ and $\|\widehat u_W\|_{P_n,2}=O_P(1)$. Hence
\[
\begin{split}
|P_n(\widehat u_X\widehat u_Y-u_Xu_Y)|
\le{}&\|\widehat u_X-u_X\|_{P_n,2}\|\widehat u_Y\|_{P_n,2}\\
&+\|u_X\|_{P_n,2}\|\widehat u_Y-u_Y\|_{P_n,2}=o_P(1).
\end{split}
\]
The LLN and first-moment consistency then give consistency of the empirically centered paired covariance $\widehat\Gamma_{XY}=(n-1)^{-1}\sum_i (\widehat u_{Xi}-P_n\widehat u_X)(\widehat u_{Yi}-P_n\widehat u_Y)$. The divisor matches the sample-variance convention; $n/(n-1)\to1$. It is retained automatically in the variance of the summed IF, including the term $2\widehat\gamma_X\widehat\gamma_Y\widehat\Gamma_{XY}$. The weak-null argument below still retains reference terms in $H_0$ unless their coefficients vanish for that particular law. No cross-margin independence is assumed.

\subsection*{S1.6 Reduced moments and proof of Corollary~\ref{cor:weaknull}}

At \(\rho_{\mathrm P}=0\), the correlation numerator uses only the three-moment vector \((\nu,\mu_a,\mu_b)^\top\), under \(\E\{a^{2+\eta}+b^{2+\eta}+(ab)^{2+\eta}\}<\infty\) for some \(\eta>0\), and its denominator needs only consistency. The squared-moment gradient coefficients vanish at the null, giving the reduced null influence. No root-n CLT for \(q_a,q_b\) is imported under these reduced conditions.

For this weaker-moment argument, retain R1--R3 and obtain R5 by the same midpoint, local identification and Gaussian-KDE arguments as in S1.8; these require only the stated lower moments and local density conditions. Apply the class proof in S1.3 to the three-moment functions and their finite scalar influence closure: their envelope can be bounded by a constant times $1+a+b+ab$, which is in $L_2(P)$ under the reduced moments. No squared-radius Donsker class or general five-moment CLT is used. The squared radii are used only for a consistent denominator and the empirical-norm bound below. Indeed, with $\Delta_X=\widehat T_X-T_X=o_P(1)$,
\[
|P_n\widehat a^2-P_na^2|
\le2|\Delta_X|P_na+\Delta_X^2=o_P(1).
\]
The LLN for $a,a^2$ (and analogously for $b,b^2$) therefore gives $\widehat v_a\to_Pv_a$, $\widehat v_b\to_Pv_b$ and $\widehat D\to_PD>0$. A root-$n$ rate for these variances is unnecessary. Thus the reduced class gives the three-moment expansion and the CLT with null influence $H_0$ in Corollary~\ref{cor:weaknull}. Put $\widehat D=\sqrt{\widehat v_a\widehat v_b}$ and write the unrestricted plug-in influence exactly as
\[
\widehat{\IF}_\rho=\widehat H+\rhophat\widehat L_\rho,
\]
where
\[
\begin{aligned}
\widehat H
&=\{\widehat{\IF}_\nu-\widehat\mu_b\widehat{\IF}_{\mu_a}
       -\widehat\mu_a\widehat{\IF}_{\mu_b}\}/\widehat D,\\
\widehat L_\rho
&=\frac{\widehat\mu_a}{\widehat v_a}\widehat{\IF}_{\mu_a}
 +\frac{\widehat\mu_b}{\widehat v_b}\widehat{\IF}_{\mu_b}
 -\frac{\widehat{\IF}_{q_a}}{2\widehat v_a}
 -\frac{\widehat{\IF}_{q_b}}{2\widehat v_b}.
\end{aligned}
\]
The reduced class argument gives consistency of the empirical variance of $\widehat H$ for the null IF variance; the denominator moments are used only as consistent scalar coefficients. On the localized event, the marginal reference influences are uniformly bounded and their coefficients are bounded in probability. Consequently, for some $C_n=O_P(1)$,
\[
P_n\widehat L_\rho^2
\le C_n\{1+P_n\widehat a^4+P_n\widehat b^4\}.
\]
This bound includes the linear-profile terms and all reference terms, not only the two quadratic-profile components.

For the unrestricted empirical studentizer, \(\widehat\rho_{\mathrm P}=O_P(n^{-1/2})\). Finite second moments imply

\[
\frac{P_na^4}{n}\le\frac{\max_i a_i^2}{n}P_na^2=o_P(1),\qquad
\widehat\rho_{\mathrm P}^2P_na^4=o_P(1).
\]

The maximum term used here follows directly from integrability: for every $\epsilon>0$,
\[
\Prob\!\left(\max_i a_i^2>n\epsilon\right)
\le n\Prob(a^2>n\epsilon)
\le\frac{\E\{a^2\ind{a^2>n\epsilon}\}}{\epsilon}\longrightarrow0.
\]
Combine this with $P_na^2=O_P(1)$ and $n\rhophat^2=O_P(1)$; no independence between these random quantities is required. Also $P_n(\widehat a^2-P_n\widehat a^2)^2\le P_n\widehat a^4$, so empirical centering does not invalidate the bound.

For fitted radii, $\widehat a_i\le a_i+|\widehat T_X-T_X|$ gives $P_n\widehat a^4\le8P_na^4+8|\widehat T_X-T_X|^4$, and similarly for $b$. Hence $\rhophat^2P_n\widehat L_\rho^2=o_P(1)$. Empirical centering cannot increase this norm. More explicitly,
\[
|\rhophat P_n(\widehat H\widehat L_\rho)|
\le (P_n\widehat H^2)^{1/2}
     (\rhophat^2P_n\widehat L_\rho^2)^{1/2}=o_P(1).
\]
It is this weighted cross term that is required, not $P_n(\widehat H\widehat L_\rho)=o_P(1)$. The same bound applies after empirical centering. Thus the unrestricted empirical studentizer has the same null variance limit as the reduced influence. When fourth moments are infinite it does not establish population \(L_2(P)\) consistency of an unrestricted plug-in IF having a nonzero squared-profile coefficient. This proves the variance and studentized conclusions of Corollary~\ref{cor:weaknull}; it is not a general nonzero-effect confidence theorem.

An analytic scope example is provided by independent $t_3$ margins. They satisfy the reduced moments for $0<\eta<1$, have independent population radii and positive regular boundary densities, but infinite fourth moments. Conditional on fitted coefficients with $\rhophat\ne0$, the unrestricted plug-in IF contains a nonzero quadratic term in a fresh $x$ with $y$ fixed. Other terms grow at most linearly in $x$, apart from bounded reference influences. Squaring and integrating against the $t_3$ tail therefore diverges. This does not contradict the empirical-norm argument above. No additional simulation study is used for this example.

The same reduced class, Taylor expansion and variance argument also cover the secondary normalized cross-moment $C$ defined in Supplement S3.1. It uses only \(M_C=(\nu,\mu_a,\mu_b)^\top\) under the same moments, and
\[
\IF_C=\frac{\IF_\nu}{\mu_a\mu_b}
-C\frac{\IF_{\mu_a}}{\mu_a}-C\frac{\IF_{\mu_b}}{\mu_b}.
\]

\subsection*{S1.7 Numerical roots and software boundary}

The mathematical procedure requires an empirical root or a consistent approximation with score residual $o_P(n^{-1/2})$. The focused software interface accepts a root only after an exact represented-input residual check against $10^{-8}/n$. A finite iteration budget or exhausted machine resolution causes an explicit failure. The IRLS solver uses a location-change stopping criterion, as specified for the relevant simulation designs in S2.2.

A useful deterministic check distinguishes a score residual from its effect on a fitted location. At the same fitted scale $\widehat s$, write $q_n(t)=P_n\psi_c\{(W-t)/\widehat s\}$ and let $t_*$ be an exact root. If $P_n\ind{|W-u|<c\widehat s}\ge\alpha>0$ for almost every $u$ between a computed location $\widetilde t$ and $t_*$, the piecewise-linear score is absolutely continuous and integration of $q_n'(u)=-P_n\ind{|W-u|<c\widehat s}/\widehat s$ gives
\[
 |\widetilde t-t_*|\le
 \frac{\widehat s}{\alpha}|q_n(\widetilde t)|.
\]
The lower bound is conditional on the stated segment; it is not a universal bound near degeneracy. The complete variance must still be recomputed, since changing the location changes active sets and profile moments. S2.2 records the flagged fits and their recomputation.

\paragraph{An explicit residual rule and its scope.}
Let $\varepsilon_n=10^{-8}/n$. In ideal real arithmetic, accept an empirical location $\widetilde T$ only when $|q_n(\widetilde T)|\le\varepsilon_n$. Then $\sqrt n|q_n(\widetilde T)|\le10^{-8}/\sqrt n\to0$. The precision constant is not selected to tune statistical calibration. The score is continuous, nonincreasing and $1/\widehat s$-Lipschitz, with opposite weak signs at the sample minimum and maximum. A root-containing bracket of width $L$ has a midpoint score bounded by $L/(2\widehat s)$. Thus bisection with a growing iteration budget achieves this rule in finitely many steps for every finite positive-scale sample in ideal arithmetic, even if the root is nonunique.

At a regular law, scale consistency and the score LLN preserve the strict population signs at $T-\epsilon$ and $T+\epsilon$. Since $\varepsilon_n\to0$, any accepted location is consistent. To make the local slope bound explicit, write $s=kd$. Since $A=\Prob(|W-T|<cs)>0$, choose $\epsilon>0$ such that $p=\Prob(|W-T|\le cs-3\epsilon)>0$. On the event $c|\widehat s-s|\le\epsilon$ and $\max\{|\widetilde T-T|,|T_*-T|\}\le\epsilon$, every $u$ on the segment between the computed and exact roots satisfies
\[
P_n\ind{|W-u|<c\widehat s}
\ge P_n\ind{|W-T|\le cs-3\epsilon}\to_P p.
\]
Consistency makes this event have probability tending to one; the fixed-set LLN gives a simultaneous lower bound $p/2$, and $\widehat s\le2s$ with probability tending to one. Thus a residual at most $\epsilon_0/n$ gives
\[
|\widetilde T-T_*|\le\frac{4s\epsilon_0}{pn}=O_P(n^{-1})
\]
on these events. In particular this applies to the displayed rule with $\epsilon_0=10^{-8}$. This establishes first-order equivalence under the stated regular conditions; it is not a uniform result near degeneracy.

The numerical check treats floating-point inputs as exact represented numbers. Ideal-arithmetic termination of bisection is separate from the success of a fixed-precision implementation. An active fraction at one returned root is not a lower bound along the segment to an exact root.

\paragraph{Equality conventions in finite samples.}
Reference and point-estimate equivariance do not assert exact reflection equivariance of every finite-sample studentizer. The implemented median influence uses $1/2-\ind{w\le\widehat m}$; an observation equal to an odd-sample median therefore has value $-1/2$ before division by the density, and this value does not negate on reflection. Such observed-boundary conventions can cause a small plug-in IF/SE discrepancy. They do not change the continuous-law population IF or its pointwise consistency argument.

\subsection*{S1.8 Proofs of the general inference results}

\begin{proof}[Proof of Theorem~\ref{thm:regular}]
The median and MAD Bahadur expansions, together with differentiation of the Huber equation, give the nuisance influences in \eqref{eq:IFmedian}--\eqref{eq:IFhuber}.

Stack the two margins as
\[
\theta_{XY}
=
(m_X,d_X,T_X,m_Y,d_Y,T_Y)^\top.
\]
The nuisance derivative matrix is block diagonal across margins, but the covariance of the six estimating scores is generally not block diagonal. All empirical sums are over the observed pairs.

Consistency localizes the fitted nuisance values and scalar coefficients. R6 and $L_2(P)$ continuity imply
\[
\mathbb G_n
\bigl(f_{\widehat\theta}-f_{\theta_0}\bigr)
=
\op(1),
\qquad
\mathbb G_n=\sqrt n(P_n-P),
\]
for the required moment functions. The population Taylor terms yield the reference contributions displayed in Section~\ref{sec:inference}. Thus the five profile moments admit a complete joint asymptotic linear representation.

The correlation map is continuously differentiable at positive profile variances. The finite-dimensional delta method gives \eqref{eq:fullIF}, and the IID CLT applies under R4.

S1.5 proves population-norm and empirical second-moment consistency of the complete paired plug-in influence, including empirical centering. Combining that result with the expansion and Slutsky's theorem proves the studentized limit.
\end{proof}

\begin{proof}[Proof of Corollary~\ref{cor:implementedregular}]
R2 implies consistency and local identification of the midpoint median and raw MAD (S1.1), with $\widehat d>0$ with probability tending to one. The deterministic bounded-score GC bounds of Lemma~\ref{lem:profileclasses} do not require Huber-fit consistency. For each fixed $\epsilon>0$, uniqueness of the population root and monotonicity give strict population score signs at $T-\epsilon$ and $T+\epsilon$. The score LLN and scale consistency preserve these signs. Since the accepted residual is at most $\epsilon_0/n\to0$, monotonicity traps every accepted empirical location between those two endpoints with probability tending to one. Thus the selected empirical location is consistent.

The residual bound is $o(n^{-1/2})$; the explicit inner-interval bound in S1.7 also gives $O_P(n^{-1})$ error relative to a local exact root. S1.1--S1.2 now give the paired quantile and Huber linearizations. Existence of a measurable selection with that bound follows from the deterministic bracket construction in S1.7 in ideal real arithmetic. R3 and R4 imply finite, nonzero marginal variance. The local Gaussian-KDE proof in S1.5 therefore applies to the sample-SD bandwidth and fitted boundary evaluations. This establishes all of R5 for the specified mathematical procedure.

The GC bounds and continuous mapping give consistency of $A,B$, signed weights, moment estimates and all denominator coefficients. Their population denominators are positive, so the fitted scalar coefficients lie in deterministic compact sets with probability tending to one. Lemma~\ref{lem:profileclasses} then supplies R6 for the fitted procedure, and Theorem~\ref{thm:regular} applies. To define a total random variable, the mathematical statistic can be completed arbitrarily outside the event of positive fitted scales and denominators, whose probability tends to one; the software instead reports invalid returns. This completion neither hides a failure nor asserts finite-machine success.
\end{proof}
\subsection*{S1.9 Proof for the shared-sign example}
\phantomsection\label{app:model}
\begin{proof}[Proof of Proposition~\ref{prop:sharedsign}]
Let $F_R$ denote the CDF of $\exp(\tau G_1)$. For $x>0$,
\[
F_X(x)=\frac12+\frac12F_R(x)>\frac12,
\]
and for $x<0$,
\[
F_X(x)=\frac12\{1-F_R(-x)\}<\frac12.
\]
Thus the unique median is zero, and the median of $|X|$ is one. Symmetry and the odd Huber score give a zero population Huber root. Every finite clipping interval has positive probability, so the population score is strictly decreasing and the root is unique.

The profiles $|X|=\exp(\tau G_1)$ and $|Y|=\exp(\tau G_2)$ are independent, with positive variances. Hence $\rhop=0$ (and the secondary normalized cross-moment in S3.1 equals one).

For $x\ne0$, the marginal density is
\[
f_X(x)
=
\frac{1}{2\tau|x|}
\phi\left(\frac{\log|x|}{\tau}\right),
\]
which tends to zero as $x\to0$. The densities at the MAD boundaries $\pm1$ are positive.

Fix $L_*>0$. On an unbalanced sign sample, the absolute midpoint sample median is at least the minimum observed radius. Therefore
\[
\Prob\{\sqrt n|\widehat m|\le L_*\}
\le
\Prob(\text{exact sign balance})
+
nF_R(L_*/\sqrt n).
\]
The first term is $O(n^{-1/2})$ for even $n$ and zero for odd $n$. For fixed $\tau>0$, the Gaussian lower-tail decay makes the second term tend to zero. Thus $\sqrt n|\widehat m|\to\infty$ in probability, although $\widehat m$ is consistent.

Finally,
\[
A
=
\Prob\{\exp(\tau G_1)<ck\}
=
\Phi\left(\frac{\log(ck)}{\tau}\right),
\]
and differentiation of the population Huber score at scale $k$ gives slope $-A/k$.
\end{proof}

For \eqref{eq:meanerrors}, $\E X=\E Y=0$, $\E(XY)=\E R_X\E R_Y=e^{\tau^2}$ and $\E X^2=\E Y^2=e^{2\tau^2}$. Cross-unit terms vanish by IID sampling, which gives the three sample-mean identities. On the event $\mathcal N$ of Section~\ref{sec:failure}, $R_{X,i}\ge|\widehat T_X|$, so $S_iR_{X,i}-\widehat T_X$ is zero or has the sign $S_i$. Hence $\widehat a_i=S_i(S_iR_{X,i}-\widehat T_X)=R_{X,i}-S_i\widehat T_X$, and likewise $\widehat b_i=R_{Y,i}-S_i\widehat T_Y$. Equation~\eqref{eq:samplecov} follows by bilinearity of empirical covariance. It retains all empirical cross terms.

\clearpage

\section{Simulation designs, full results and diagnostics}
\label{app:simulation}
\subsection*{S2.1 Sampling and Monte Carlo reporting}
All designs use independent units and preserve the observed pairing. No failed replication is replaced. For $R$ valid replications and an estimated probability $\widehat p$, the reported MCSE is $\{\widehat p(1-\widehat p)/R\}^{1/2}$; 95\% Wilson intervals use $z_{.975}$. A paired method difference uses the empirical standard deviation of its within-replication differences divided by $\sqrt R$. Tables~\ref{tab:stages_full}--\ref{tab:gaussian} report all cells of the main experiments. All scheduled fits in these studies were valid.

The shared-sign model uses $\tau=.10,.40$, $n=80,640$, and 2,000 replications per cell. NumPy PCG64 uses \texttt{SeedSequence([2026090901, round(100*tau), n, rep])}. Draw the sign vector first, followed by independent normal vectors $G_1,G_2$, and set $X=S\exp(\tau G_1)$, $Y=S\exp(\tau G_2)$. The replication index starts at zero. All four fits share the same draw.

The regular-null models are $X=S|G_1|,Y=S|G_2|$ with independent standard normals and a common Rademacher sign; independent $t_5$ margins; and independent $X=\exp(1.1G_1)$, $Y\sim\operatorname{Gamma}(.7,1)$. Each cell uses 1,000 draws from a sequential PCG64 stream. Table~\ref{tab:null_full} gives all cell seeds.

For the nonzero lognormal laws, use an $n\times2$ standard-normal array $g$, and set $X=\exp(\tau g_{i0})$, $Y=\exp\{\tau(.4g_{i0}+\sqrt{1-.4^2}g_{i1})\}$. Each $n=160,640,2560$ has 2,000 replications. The PCG64 seed map is \texttt{SeedSequence([root, n, rep])}, with root $2026090701$ for $\tau=.6$ and $2026092001$ for $\tau=.3$. Fitted full-IF, direct-only and fixed-population-reference calculations share each draw.

For the Gaussian benchmark, draw an $n\times2$ standard-normal array $g$ and set $X_i=g_{i0}$ and $Y_i=r g_{i0}+\sqrt{1-r^2}g_{i1}$. Use $r=.5,.8$ and 1,000 replications at each $n=160,640,2560$. Its map is \texttt{SeedSequence([2026111801, round(100*r), n, rep])}. Its target is given exactly by \eqref{eq:gaussiantruth}. The computations used Python 3.12.3, NumPy 1.26.4 and SciPy 1.16.3; the lock file and generator call order are part of reproduction.

\subsection*{S2.2 Stage-specific influences and solver settings}
For arbitrary fitted references, write $a_{ci}=|X_i-t_X|-\bar a$, $b_{ci}=|Y_i-t_Y|-\bar b$, $v_a=n^{-1}\sum_i a_{ci}^2$, $v_b=n^{-1}\sum_i b_{ci}^2$ and $D=\sqrt{v_av_b}$. The direct IF is
\[
\ell_{0i}=\frac{a_{ci}b_{ci}}D-
\frac{\rhophat}{2}\left(\frac{a_{ci}^2}{v_a}+\frac{b_{ci}^2}{v_b}\right).
\]
The stage-aware IF adds the fitted reference contributions $\widehat\gamma_X\widehat{\IF}_{T_X,i}+ \widehat\gamma_Y\widehat{\IF}_{T_Y,i}$, with coefficients in S1.4. Both SEs use the centered sum of squared IF values divided by $n(n-1)$.

At Stage 1, $t_X=t_Y=0$ and both reference influences are zero. At Stage 2, fix $s=k$ and use $\IF_T=(s/A)\psi_c$. At Stage 3, fix $m=0$, estimate $d=\Med|W|$, and use
\[
\IF_d(w)=\frac{.5-\ind{|w|\le d}}{f(d)+f(-d)},\qquad
\IF_T=(s/A)\psi_c-(B/A)k\IF_d.
\]
Stage 4 uses the complete empirical chain. Stages 2--3 use \texttt{brentq} on the sample range with absolute tolerance $10^{-13}$. The full-fit shared-sign, null and log-SD $.6$ studies use at most 100 iteratively reweighted updates, stopping when location change is below $10^{-10}\max(1,\widehat s)$. The log-SD $.3$ and Gaussian studies use the residual-checked procedure of S1.7. All use $k=1.4826$, $c=1.345$ and the Gaussian KDE described in S1.5.

In the $\tau=.10,n=640$ shared-sign cell, records 70 and 1622 had bracketed-root discrepancies $1.410854\times10^{-5}$ and $1.790506\times10^{-6}$ in fitted-scale units. Recomputing the complete IF changed the correlation by $-4.572481\times10^{-7}$ and $-4.681389\times10^{-7}$ and relative SE by $-3.02298\times10^{-5}$ and $-1.397699\times10^{-5}$. Both stage-aware and direct-only decisions were unchanged. For the moderate-skew study, all 6,000 IRLS-versus-checked comparisons had the same coverage decision; the maximum absolute relative SE difference was below $7.47\times10^{-11}$. These checks concern numerical differences at the recorded samples.
\begin{table}[htbp]
\centering\small
\caption{All four reference stages. Each row has 2,000 valid replications. Both $\tau$ values have nonregular median density. Stage-aware rejection uses the regular-law formula described in Section~\ref{sec:scalecollapse}.}
\label{tab:stages_full}
\begin{tabular}{rrlrccc}
\toprule
$\tau$ & $n$ & References & Mean $\rhophat$ & Stage-aware & 95\% Wilson & Direct-only\\
\midrule
0.10 & 80 & Fixed reference & 0.0006 & 0.0720 & [0.0615, 0.0842] & 0.0720 \\
0.10 & 80 & Fixed scale & 0.3804 & 0.2235 & [0.2058, 0.2423] & 0.6785 \\
0.10 & 80 & Fixed median & 0.3804 & 0.2235 & [0.2058, 0.2423] & 0.6785 \\
0.10 & 80 & Full fit & 0.8207 & 0.7550 & [0.7357, 0.7733] & 0.9035 \\
0.10 & 640 & Fixed reference & -0.0006 & 0.0525 & [0.0436, 0.0632] & 0.0525 \\
0.10 & 640 & Fixed scale & 0.1117 & 0.0330 & [0.0260, 0.0418] & 0.4875 \\
0.10 & 640 & Fixed median & 0.1117 & 0.0330 & [0.0260, 0.0418] & 0.4875 \\
0.10 & 640 & Full fit & 0.6306 & 0.5510 & [0.5291, 0.5727] & 0.8270 \\
0.40 & 80 & Fixed reference & -0.0035 & 0.0755 & [0.0647, 0.0879] & 0.0755 \\
0.40 & 80 & Fixed scale & 0.0616 & 0.0490 & [0.0404, 0.0594] & 0.1605 \\
0.40 & 80 & Fixed median & 0.0616 & 0.0485 & [0.0399, 0.0588] & 0.1610 \\
0.40 & 80 & Full fit & 0.0693 & 0.0430 & [0.0350, 0.0528] & 0.1780 \\
0.40 & 640 & Fixed reference & 0.0007 & 0.0615 & [0.0518, 0.0729] & 0.0615 \\
0.40 & 640 & Fixed scale & 0.0102 & 0.0505 & [0.0417, 0.0610] & 0.0785 \\
0.40 & 640 & Fixed median & 0.0102 & 0.0505 & [0.0417, 0.0610] & 0.0785 \\
0.40 & 640 & Full fit & 0.0101 & 0.0505 & [0.0417, 0.0610] & 0.0770 \\
\bottomrule
\end{tabular}
\end{table}
\begin{table}[htbp]
\centering\small
\caption{Full-fit mechanism summaries. Absolute medians, scales and active fractions are averaged over both margins and all 2,000 replications. Reference correlation is calculated across replications. The population scale is $1.4826$ in every cell.}
\label{tab:mechanism}
\begin{tabular}{rrcccc}
\toprule
$\tau$ & $n$ & Mean $|\widehat m|$ & Mean $\widehat s$ & $\Corr(\widehat T_X,\widehat T_Y)$ & Active fraction\\
\midrule
0.10 & 80 & 0.782 & 0.535 & 0.985 & 0.473 \\
0.10 & 640 & 0.795 & 0.618 & 0.987 & 0.372 \\
0.40 & 80 & 0.524 & 1.478 & 0.893 & 0.943 \\
0.40 & 640 & 0.445 & 1.592 & 0.869 & 0.971 \\
\bottomrule
\end{tabular}
\end{table}
\begin{table}[htbp]
\centering\small
\caption{All six regular-null cells, each with 1,000 valid replications. Rejection is nominal .05 using the complete paired IF.}
\label{tab:null_full}
\begin{tabular}{lrrcc}
\toprule
Law & $n$ & Cell seed & Rejection & 95\% Wilson\\
\midrule
Normal shared sign & 160 & 2026182461 & 0.0520 & [0.0399, 0.0676] \\
Normal shared sign & 640 & 2026282941 & 0.0440 & [0.0329, 0.0586] \\
Independent $t_5$ & 320 & 2026382621 & 0.0750 & [0.0603, 0.0930] \\
Independent $t_5$ & 640 & 2026482941 & 0.0590 & [0.0460, 0.0754] \\
Independent strong skew & 640 & 2026582941 & 0.1220 & [0.1031, 0.1437] \\
Independent strong skew & 2560 & 2026684861 & 0.0820 & [0.0666, 0.1006] \\
\bottomrule
\end{tabular}
\end{table}

\subsection*{S2.3 Population targets and complete skew-law results}
For log-SD $.6$, split adaptive quadrature with analytic truncated-lognormal moments gives $\rhop=.19347511885804566$ and $T=1.079808861$. Each marginal reference coefficient is $-.1498137685$. Knot-split variance quadrature at 24, 48 and 72 nodes per interval gives, at the highest order, full variance $2.9303440362$, direct variance $2.9351254471$, nuisance variance $.0299246713$, and twice the direct--nuisance covariance $-.0347060822$. Four contamination directions at $\epsilon=10^{-6}$ give maximum scaled IF discrepancy $1.596\times10^{-5}$.

For log-SD $.3$, the corresponding target is $.1625386847281758$, $T=1.0208816124782667$, and raw MAD $.200080494777416$. Each marginal reference coefficient is $-.2897114962$. The full, direct and nuisance variances are $1.7693251308$, $1.7774794886$ and $.0235592223$; twice the covariance is $-.0317135802$. The variance quadrature was checked at 48 and 72 nodes per interval. The four-direction derivative discrepancy is at most $1.230\times10^{-5}$. These decompositions explain why the nonzero reference terms change the variance very little in both laws.

Tables~\ref{tab:skew_6}--\ref{tab:skew_3} use F for complete IF, D for direct-only at the same fitted references, and O for the population-reference oracle. Bias is relative to the stated target, SD is the empirical sampling standard deviation, and SE is its reported mean. The complete-IF minus direct-only coverage differences for log-SD $.6$ are $.0045,.0005,.0005$, with paired MCSEs $.001800,.000500,.000866$. For log-SD $.3$, they are $.0055,.0010,-.0005$, with MCSEs $.001933,.000707,.000500$.
\begin{table}[htbp]
\centering\small
\caption{Complete results for log-SD $.6$, latent correlation $.4$. Each row has 2,000 valid replications and zero failures.}
\label{tab:skew_6}
\begin{tabular}{rrcccccc}
\toprule
$n$ & Method & Coverage & 95\% Wilson & Bias & SD & Mean SE & SE/SD\\
\midrule
160 & F & 0.8580 & [0.8420, 0.8726] & -0.00782 & 0.12425 & 0.10434 & 0.8397 \\
160 & D & 0.8535 & [0.8373, 0.8683] & -0.00782 & 0.12425 & 0.10342 & 0.8323 \\
160 & O & 0.8485 & [0.8321, 0.8635] & -0.00918 & 0.12502 & 0.10336 & 0.8268 \\
640 & F & 0.9115 & [0.8983, 0.9232] & -0.00247 & 0.06684 & 0.06015 & 0.8999 \\
640 & D & 0.9110 & [0.8977, 0.9227] & -0.00247 & 0.06684 & 0.06010 & 0.8991 \\
640 & O & 0.9050 & [0.8914, 0.9171] & -0.00244 & 0.06699 & 0.06006 & 0.8967 \\
2560 & F & 0.9270 & [0.9148, 0.9376] & -0.00083 & 0.03338 & 0.03226 & 0.9664 \\
2560 & D & 0.9265 & [0.9142, 0.9371] & -0.00083 & 0.03338 & 0.03227 & 0.9669 \\
2560 & O & 0.9290 & [0.9169, 0.9395] & -0.00088 & 0.03355 & 0.03227 & 0.9620 \\
\bottomrule
\end{tabular}
\end{table}
\begin{table}[htbp]
\centering\small
\caption{Complete results for log-SD $.3$, latent correlation $.4$. Each row has 2,000 valid replications and zero failures.}
\label{tab:skew_3}
\begin{tabular}{rrcccccc}
\toprule
$n$ & Method & Coverage & 95\% Wilson & Bias & SD & Mean SE & SE/SD\\
\midrule
160 & F & 0.9045 & [0.8908, 0.9166] & -0.00153 & 0.10355 & 0.09425 & 0.9103 \\
160 & D & 0.8990 & [0.8850, 0.9115] & -0.00153 & 0.10355 & 0.09359 & 0.9038 \\
160 & O & 0.9050 & [0.8914, 0.9171] & -0.00132 & 0.10356 & 0.09341 & 0.9020 \\
640 & F & 0.9355 & [0.9239, 0.9455] & -0.00174 & 0.05134 & 0.05044 & 0.9825 \\
640 & D & 0.9345 & [0.9228, 0.9445] & -0.00174 & 0.05134 & 0.05044 & 0.9826 \\
640 & O & 0.9355 & [0.9239, 0.9455] & -0.00167 & 0.05128 & 0.05042 & 0.9833 \\
2560 & F & 0.9365 & [0.9250, 0.9464] & -0.00124 & 0.02672 & 0.02587 & 0.9681 \\
2560 & D & 0.9370 & [0.9255, 0.9468] & -0.00124 & 0.02672 & 0.02591 & 0.9698 \\
2560 & O & 0.9375 & [0.9260, 0.9473] & -0.00135 & 0.02666 & 0.02591 & 0.9719 \\
\bottomrule
\end{tabular}
\end{table}
\begin{table}[htbp]
\centering\small
\caption{Post hoc Fisher-transform comparison on the same complete-IF records. Paired MCSE refers to Fisher minus Wald coverage. Below/above are Wald intervals wholly below/above truth. Each row uses 2,000 replications.}
\label{tab:tails}
\begin{tabular}{rrccccc}
\toprule
Log-SD & $n$ & Wald & Fisher & Paired MCSE & Below & Above\\
\midrule
0.6 & 160 & 0.8580 & 0.8695 & 0.00286 & 0.1115 & 0.0305 \\
0.6 & 640 & 0.9115 & 0.9145 & 0.00173 & 0.0695 & 0.0190 \\
0.6 & 2560 & 0.9270 & 0.9285 & 0.00132 & 0.0595 & 0.0135 \\
0.3 & 160 & 0.9045 & 0.9135 & 0.00244 & 0.0655 & 0.0300 \\
0.3 & 640 & 0.9355 & 0.9350 & 0.00132 & 0.0420 & 0.0225 \\
0.3 & 2560 & 0.9365 & 0.9375 & 0.00071 & 0.0430 & 0.0205 \\
\bottomrule
\end{tabular}
\end{table}

Replacing the estimated SE by the population asymptotic SE in the log-SD $.6$ study gives coverage $.9675,.9590,.9580$ at the three sample sizes. This infeasible substitution changes both the random scale and its dependence on the estimate; it is a diagnostic for studentization. The Fisher calculation in Table~\ref{tab:tails} uses the same estimate and SE, with no refitting or new simulation.

\subsection*{S2.4 Gaussian benchmark and computational entry points}
\begin{table}[htbp]
\centering\small
\caption{All six Gaussian benchmark cells, each with 1,000 scheduled and valid replications, zero failures, and the residual-checked solver. The target is the correlation of absolute Gaussian values in \eqref{eq:gaussiantruth}.}
\label{tab:gaussian}
\begin{tabular}{rrccccc}
\toprule
$r$ & $n$ & $\rhop$ & Coverage & 95\% Wilson & Bias & SE/SD\\
\midrule
0.5 & 160 & 0.223941 & 0.9390 & [0.9224, 0.9522] & -0.00137 & 0.9811 \\
0.5 & 640 & 0.223941 & 0.9360 & [0.9191, 0.9496] & 0.00053 & 0.9625 \\
0.5 & 2560 & 0.223941 & 0.9440 & [0.9280, 0.9566] & 0.00005 & 0.9666 \\
0.8 & 160 & 0.598876 & 0.9370 & [0.9202, 0.9505] & -0.00171 & 0.9893 \\
0.8 & 640 & 0.598876 & 0.9460 & [0.9302, 0.9584] & -0.00104 & 1.0113 \\
0.8 & 2560 & 0.598876 & 0.9460 & [0.9302, 0.9584] & 0.00001 & 0.9847 \\
\bottomrule
\end{tabular}
\end{table}

{\raggedright The public entry points are \texttt{reproduce\_arxiv\_tables.py} for all displayed numerical bodies, \texttt{summarize\_revision\_evidence.py} for mechanism and Fisher diagnostics, and \texttt{run\_gaussian\_positive\_control.py} for the Gaussian simulation. They read or write separate result directories. Simulation reruns and the exact environment are documented in \texttt{REPRODUCE.md}. Record identifiers and source hashes accompany the outputs.\par}
\clearpage

\section{Related targets and exact identities}
\subsection*{S3.1 A secondary normalized cross-moment}
For the same distance profiles, let $C=\nu/(\mu_a\mu_b)$ when both means are positive. Then
\begin{equation}
C=1+\rhop\,\CV(a)\CV(b).
\label{eq:Cidentity}
\end{equation}
The corresponding sample identity uses the same profiles and empirical moments. Thus $C-1$ combines profile association and marginal relative spread. It is separate from the Pearson-correlation definition of $c_\delta$ in \citet{hoorn2026}.

\subsection*{S3.2 All-to-all profiles}
The public version 3 of \citet{hoorn2026} defines power-mean distance profiles and correlates the resulting vectors. For finite positive $p$, using the off-diagonal normalization,
\[
D_{W,i}^{(p)}=\left\{\frac1{n-1}\sum_{j\ne i}|W_i-W_j|^p\right\}^{1/p},
\qquad c_\delta^{(p)}=\operatorname{corr}_n(D_X^{(p)},D_Y^{(p)}).
\]
A common positive normalization leaves this Pearson correlation unchanged. For $p=2$, with $s_{X,n}^2=n^{-1}\sum_j(X_j-\bar X)^2$,
\begin{equation}
(D_{X,i}^{(2)})^2=\frac n{n-1}\{(X_i-\bar X)^2+s_{X,n}^2\}.
\label{eq:oldidentity}
\end{equation}
Indeed, expanding the square gives $\sum_j(X_i-X_j)^2=n(X_i-\bar X)^2+\sum_j(X_j-\bar X)^2$, since the centered cross sum vanishes. The all-to-all profile includes a common variance floor as well as a different center. Positive profile variances are required for either correlation; for $n=2$, both all-to-all profiles are constant.

\subsection*{S3.3 Further comparisons}
The signed coefficient of \citet{stavig1982} compares signed standardized values through absolute discrepancies. The opposing-line coefficient of \citet{pareto2024} uses a joint slope and residual-median fit. For $Y=-X$ with a continuous symmetric nondegenerate $X$, equivariant reference distances give $\rhop=1$, whereas the signed opposing-line coefficient is $-1$. This endpoint comparison separates the targets; it is outside the positive-IF-variance condition for Wald inference.

Linear Lancaster correlation \citep{holzmann2025} combines signed and squared association:
\[
\rho_{L,\ell}=\max\{|\Corr(X,Y)|,|\Corr(\check X^2,\check Y^2)|\},
\quad \check X=(X-\E X)/\sqrt{\Var(X)}.
\]
For standard bivariate normal margins with correlation $r$, this is $|r|$, whereas our target is \eqref{eq:gaussiantruth}; at $|r|=.4$ the two values are $.4$ and approximately $.14212$. Falk's comedian uses a median of paired signed deviations \citep{falk1997}; its robust covariance construction and asymptotic analysis provide another antecedent with a different aggregation and target. These comparisons locate the contribution in the inference for the specified reference chain.

\end{document}